\documentclass[reprint, amsmath, amssymb, aps, prd]{revtex4-2}

\usepackage{graphicx}% Include figure files
\usepackage{dcolumn}% Align table columns on decimal point
\usepackage{bm}% bold math
\usepackage{tikz}
\usetikzlibrary{arrows.meta, positioning}

\begin{document}

%\preprint{APS/123-QED}

\title{Constraints on Quintessence Potentials from Tomographic Alcock–Paczy\'{n}ski Test Results}

%---------------------------------------------------------
%---------------------------------------------------------
\author{Zahra Davari}
%[orcid=0000-0001-5498-1228]
\affiliation{School of Physics, Korea Institute for Advanced Study (KIAS),\\85 Hoegiro, Dongdaemun-gu, Seoul, 02455, Republic of Korea}
%\email{zahradavari@kias.re.kr}  

%---------------------------------------------------------
\author{Changbom Park} 
\email{cbp@kias.re.kr}
%[orcid=0000-0001-9521-6397]
\affiliation{School of Physics, Korea Institute for Advanced Study (KIAS),\\85 Hoegiro, Dongdaemun-gu, Seoul, 02455, Republic of Korea}

%---------------------------------------------------------
\author{Kin-Wang Ng}
%[orcid=0000-0001-5313-8781]
\affiliation{Institute of Physics, Academia Sinica, Taipei 11529, Taiwan}
\affiliation{Institute of Astronomy and Astrophysics, Academia Sinica, Taipei 11529, Taiwan}
%\email{nkw@phys.sinica.edu.tw}
%---------------------------------------------------------
%---------------------------------------------------------
\date{\today}% It is always \today, today,
             %  but any date may be explicitly specified

\begin{abstract}
We constrain physically motivated quintessence dark energy models using a
likelihood-guided mapping approach in which the likelihood in $(\Omega_m, w_0, w_a)$ — derived from the tomographic Alcock–Paczy\'{n}ski test combined with Type Ia supernova and Baryon Acoustic Oscillation analyses — serves as a data-driven interface via the 
Chevallier--Polarski--Linder (CPL) parametrization.  
For each scalar-field potential, we numerically solve the background 
scalar-field dynamics and characterize the resulting equation-of-state history over the observed
redshift range using an effective CPL parametrization, $(w_0^{\rm eff}, w_a^{\rm eff})$. 
The externally derived three-dimensional probability distribution in	$(\Omega_m,w_0,w_a)$ then induces a likelihood-guided probability distribution over the	underlying quintessence parameter space without requiring recomputation of the full observational likelihood.
We apply this framework to exponential, Pseudo--Nambu--Goldstone boson 
(PNGB), and inverse power-law (IPL) dark energy potentials. For 
the exponential potential,  we find a slope $\lambda = 0.96^{+0.11}_{-0.10}$, consistent with late-time cosmic acceleration; the PNGB model yields an axion decay constant $f = 3.4^{+1.2}_{-2.6}$, broadly consistent with the sufficiently flat-potential regime required for slow-roll evolution; and the IPL model favors 
a power-law index $n = 1.84^{+0.82}_{-0.67}$, for thawing-like initial conditions, indicating moderate dynamical evolution. 
We find that viable models are confined to a narrow, elongated locus in the effective CPL plane, 
substantially tighter than the external CPL distribution; its shape is set by canonical scalar-field dynamics, while its extent also depends on the observational weighting and the adopted priors.
\end{abstract}
%\keywords{Galaxies,High Energy Astrophysics, Dark energy, Quintessence}
%\keywords{Suggested keywords}%Use showkeys class option if keyword
                              %display desired
\maketitle

%\tableofcontents

%---------------------------------------------------
%----------------------------------------------------
\section{Introduction}\label{sec:intro}
%---------------------------------------------------------
Nearly three decades have passed since the discovery of the accelerated
expansion of the Universe through observations of distant Type~Ia
supernovae~\citep{SupernovaSearchTeam:1998fmf,SupernovaCosmologyProject:1998vns},
yet the physical origin of this phenomenon remains unknown.
At the level of background dynamics, proposed explanations broadly fall
into two classes: modifications of general relativity on cosmological
scales, or the introduction of an additional energy component with
negative pressure.
The latter scenario, commonly referred to as dark energy (DE), provides
the basis of the standard $\Lambda$CDM model, which has been remarkably
successful in describing a wide range of cosmological observations
\citep{Copeland:2006wr}.

Despite its empirical success, it remains unclear whether dark energy is truly
a cosmological constant with an equation-of-state parameter $w=-1$ or some
field(s) having $w$ different from $-1$.
\citet{Dong:2023jtk} reported a redshift-averaged equation of state,
${\bar w}=-0.903\pm0.023$, which is a $4.2\sigma$ deviation
from $w=-1$ within a constant-$w$ ($w$CDM) analysis combining the tomographic
Alcock--Paczy\'nski (AP) test over $0.025\lesssim z\lesssim0.7$
with SDSS BAO and Pantheon Type~Ia supernova (SN)
data ~\citep{Pan-STARRS1:2017jku}.
This result is consistent with the later DESI DR2 binned
reconstruction~\citep{DESI:2025zgx,Lodha:2025qbg}, which adopts a constant $w$
within each redshift bin. In the lowest bin, $0<z<0.7$, DESI DR2 BAO combined
with CMB and DES five-year (DESY5) SN data gives $w\simeq-0.89$, about $3.7\sigma$ above
$w=-1$ (Fig.~12 of Ref.~\citep{DESI:2025zgx}), which ``favors a value of $w>-1$ at high significance, inconsistent
with the $\Lambda$CDM expectation $w=-1$''; a preference
exceeding $3\sigma$ in this bin is also found with Union3
supernovae~\citep{Lodha:2025qbg}.
The close numerical agreement with \citet{Dong:2023jtk} supports consistency across analyses.
Without CMB data, the recalibrated DES-Dovekie supernovae combined with DESI DR2 BAO also give
$w=-0.909^{+0.035}_{-0.037}$ in $w$CDM~\citep{Popovic2026}.

If dark energy has ${\bar w}\ne -1$, a subsequent question is whether its
equation of state evolves with cosmic time. The preference for $w_0w_a$CDM over $\Lambda$CDM is $1.7$--$3.3\sigma$ for DESI
DR2 BAO+SN and $2.8$--$4.2\sigma$ when CMB data are
included~\citep{DESI:2025zgx}, depending on the dataset combination; the highest
values, based on the original DES five-year supernova sample, decrease to
$2.2\sigma$ and $3.2\sigma$, respectively, after its
recalibration~\citep{Popovic2026}. Since $w_0w_a$CDM allows both a constant
departure from $w=-1$ and time evolution, these model-comparison preferences do
not by themselves isolate evidence for evolution. These model-comparison preferences should also be distinguished from the marginalized
significance of a nonzero $w_a$: using late-time AP+DESI BAO+Pantheon+ data
alone, \citet{Dong:2025ukl} found $w_a$ consistent with zero and pointed out
that it was the Planck CMB data that drives the constraint toward a
dynamically evolving equation of state when joint constraints are obtained.
We therefore focus on late-time geometric probes alone and investigate
quintessence models that can accommodate an averaged departure from $w=-1$
while remaining consistent with the current lack of significant evidence for
time evolution in this late-time dataset combination.
%%%%%%%%%%%%%%%%%%%%%

Two of the most fundamental background quantities are the angular
diameter distance, $D_A(z)$, and the Hubble expansion parameter, $H(z)$.
Accurate determinations of these quantities over a wide redshift range
provide a powerful means to discriminate between a cosmological constant
and models with evolving dark energy or modified gravity.
Geometric probes are particularly valuable in this context, as they
are relatively insensitive to  assumptions about structure formation or the
growth of perturbations.

A key geometric probe of the expansion history is the
Alcock--Paczy\'nski test~\citep{Alcock:1979mp}, which exploits the
apparent anisotropy of intrinsically isotropic structures induced by an
incorrect cosmological model.
%By comparing radial and transverse clustering scales, the AP test directly constrains the combination $H(z)D_A(z)$ and thus provides a largely model-independent handle on the expansion history.
By comparing radial and transverse clustering scales, the AP test constrains the anisotropic combination of radial and transverse distance measures, commonly expressed in terms of $H(z)$ and $D_A(z)$, and thus  $H(z)D_A(z)$ provides a largely geometry-driven probe with reduced sensitivity to assumptions on structure formation.
%a largely model-independent probe of the expansion history.
When applied to galaxy clustering on intermediate and small scales,
the AP test accesses a vastly increased number of independent modes
compared to traditional large-scale observables, enabling enhanced
sensitivity to time-dependent dark energy models~\citep{Ballinger:1996cd}.

In practice, the application of the AP test is complicated by
redshift-space distortions (RSD) arising from galaxy peculiar velocities.
To mitigate these effects, an extended, or tomographic, AP method was
introduced by Park~\citep{Park:2009ja} and further developed in a series
of subsequent works~\citep{Li:2014ttl,Li:2015jra,Li:2016wbl,Li:2018nlh}.
This approach exploits the redshift evolution of the observed shape of
the two-dimensional redshift-space correlation function, which exhibits
only weak intrinsic redshift dependence over the scales of interest.
By focusing on relative shape evolution rather than the absolute clustering amplitude or absolute clustering shape, the tomographic AP method significantly reduces systematic
uncertainties associated with RSD and enables robust use of small-scale
clustering information.
High-resolution $N$-body simulations play a crucial role in this
framework by calibrating the residual cosmology dependence of the
correlation function shape in the nonlinear regime. 

Building on these developments, Dong et al.~\citep{Dong:2023jtk} and Dong and
Park~\citep{Dong:2025ukl}
presented a comprehensive tomographic AP analysis that combines galaxy
clustering measurements with an extensive suite of $N$-body simulations,
yielding externally calibrated likelihood constraints on the
Chevallier--Polarski--Linder (CPL) parametrization of dark energy.
In the present work, we make direct use of these externally reconstructed
probability distributions as an observational input to constrain
physically motivated quintessence models.

Our central goal is to establish a systematic connection
between late-time geometric constraints and the fundamental parameter
space of quintessence dark energy. The tomographic AP analysis provides
the three-dimensional probability distribution
$P_b(\Omega_m,w_0,w_a)$ over the CPL parameter space, rather than a
likelihood function of an arbitrary $H(z)$ or $w(z)$, which we use as
a data-driven interface. A direct test of each quintessence model
would instead require a dedicated suite of $N$-body simulations
calibrated across that model's scalar-field parameter space, which
lies beyond the scope of this work. Thus, for each potential we solve
the scalar-field dynamics, obtain its effective CPL representation,
and map the external tomographic AP constraints onto the
corresponding quintessence parameter space. The CPL parametrization
is therefore used as a phenomenological bridge rather than a
fundamental model, and the resulting scalar-field constraints should
be interpreted as those preferred by late-time data alone, not as
equivalents of constraints from analyses that also incorporate
early-Universe (e.g., CMB) information.

The structure of this paper is as follows.
In Section~\ref{sec:2}, we summarize the tomographic Alcock--Paczy\'{n}ski (AP) measurements,
including the simulation calibration and the resulting constraints on the CPL parametrization.
In Section~\ref{sec:3}, we introduce the likelihood-guided mapping framework and describe the
scalar-field dynamics used to connect quintessence models to the effective CPL parameters.
We then apply this methodology to specific classes of quintessence potentials and present the
resulting constraints.
Finally, in Section~\ref{sub:dis}, we discuss the physical implications of our results and
summarize our main conclusions.
%-------------------------------------------
\section{Observational Cosmological Constraints from Tomographic Alcock--Paczy\'nski Tests}
\label{sec:2}
%----------------------------------------------------------
%====================================================
\subsection{Tomographic AP Test}
\label{subsec:AP_framework}
%---------------------------------------------------------
In this section, we briefly summarize the tomographic Alcock--Paczy\'nski (AP) test and the observational results reported by \cite{Dong:2023jtk} and \cite{Dong:2025ukl}.
%The tomographic AP method exploits the redshift evolution of the anisotropic shape of the galaxy two-point correlation function (2PCF) measured in redshift space.
Rather than relying on the absolute clustering amplitude or the absolute shape of clustering, the analysis focuses on the \emph{conservation of the shape of the normalized redshift-space correlation function}, which is quite insensitive to galaxy bias and gravitational evolution.
When an incorrect cosmology is adopted in the transformation of a galaxy redshift to a comoving distance, the shape of the redshift-space two-point correlation function appears to evolve, 
%which directly constrains the combination $D_A(z)H(z)$.
which, after calibration with N-body simulations to account for nonlinear redshift-space effects, yields constraints on the combination $D_A(z)H(z)$.

The observational implementation of the tomographic AP test in
\cite{Dong:2023jtk} and \cite{Dong:2025ukl} is based on spectroscopic galaxy samples from SDSS, including the SDSS DR7 Main Galaxy Sample, BOSS LOWZ, and CMASS catalogs, spanning
the redshift range $0.025 \lesssim z \lesssim  0.7$ \citep{JKAS,BOSS:2015zan}.
To control observational systematics and redshift-space distortions, the
analysis is calibrated using high-resolution $N$-body simulations, including
the Horizon Run 4 (HR4) simulation and a large ensemble of Multiverse simulations~\citep{Kim:2015yma}.
These simulations are used to quantify the intrinsic redshift evolution of the
correlation-function shape arising from nonlinear gravitational growth and peculiar velocity effects, which is subsequently corrected for in the likelihood
construction.
The outcome of the tomographic AP analysis is a likelihood function for cosmological models, constructed by jointly comparing the
redshift evolution of the correlation-function shape across multiple redshift
bins.
%----------------------------------------------------
\subsection{Constraints on the Flat $w$CDM Model} \label{subsec:wCDM_AP}
The tomographic Alcock--Paczy\'{n}ski test was applied for the flat $w$CDM cosmological model, characterized by the matter density parameter $\Omega_m$ and a constant dark energy equation-of-state parameter $w$.
Using only late-time geometric probes, including the tomographic AP measurement combined with SDSS BAO-only measurements~\citep{Howlett:2014opa,BOSS:2016wmc,eBOSS:2020abk,eBOSS:2020fvk} and the Pantheon Type~Ia supernova sample~\citep{Pan-STARRS1:2017jku}, \citet{Dong:2023jtk} 
%a best-fit value $w>-1$ with a statistically significant deviation from a cosmological constant ($w=-0.903\pm0.023$ with deviation 4.2$\sigma$ level). 
reported a best-fit value $w=-0.903\pm0.023$ corresponding to a $4.2\sigma$ deviation from a cosmological constant ($w=-1$).
%This result, which favors $w>-1$, suggests that late-time clustering geometry may be consistent with a mildly dynamical dark energy component.
%\textcolor{blue}{This result favors a constant equation of state on the $w > -1$ side of the cosmological-constant value within the $w$CDM framework.}

Importantly, these constraints are obtained independently of cosmic microwave background data and are therefore free from assumptions about early-Universe physics. This makes the tomographic AP test a particularly valuable probe of dark energy dynamics at low redshift.
%Importantly, these constraints are obtained \textcolor{magenta}{without incorporating CMB likelihood information} and, therefore, are \textcolor{magenta}{largely insensitive to assumptions about early-Universe physics.}

%Although the flat $w$CDM model does not capture potential time variation in the dark energy equation of state,  it provides a useful phenomenological baseline for assessing departures from $\Lambda$CDM, \textcolor{red}{i.e.\ a preference for $w\neq-1$ within the constant-$w$ framework, which by itself does not imply time evolution of $w$.} In the present work, we therefore treat the $w$CDM constraints both as a consistency check and as a reference point for more general, time-dependent quintessence models.
Although the flat $w$CDM model does not capture potential time 
variation in the dark energy equation of state, it provides a 
useful phenomenological baseline for assessing departures from 
$\Lambda$CDM and for quantifying the preference for $w\neq-1$
in the late-time AP+BAO+SN combination, without necessarily implying
time evolution of the equation of state.
In the present work, we therefore treat the $w$CDM constraints 
both as a consistency check and as a reference point for more 
general, time-dependent quintessence models.
%---------------------------------------------------
%-----------------------------------------
\subsection{Constraints on the Flat $w^{\rm CPL}$CDM Model} \label{subsec:CPL_AP}
The analysis was subsequently extended to the Chevallier--Polarski-Linder (CPL)
parameterization, $w(a)=w_0+w_a(1-a)$, which provides a phenomenological
description of time-dependent dark energy 
~\citep{Chevallier:2000qy,Linder:2002et}. 
Using the full tomographic AP framework combined with DESI BAO~\citep{DESI:2025zgx} and Pantheon+
supernova data~\citep{Scolnic:2021amr,Brout:2022vxf}, \cite{Dong:2025ukl} derived a three-dimensional likelihood in
the parameter space $(\Omega_m,w_0,w_a)$. 
%\textcolor{magenta}{Unlike the $w$CDM analysis of Ref.~\citep{Dong:2023jtk}, which used the original Pantheon compilation, this analysis uses the updated Pantheon+ sample; the distribution $P_b(\Omega_m,w_0,w_a)$ adopted in the present work is therefore based on AP+DESI-BAO+Pantheon+.}
The resulting posterior distributions for the CPL parameters are shown in Figure~3 of Ref.~\citep{Dong:2025ukl}.

They reported constraints of $w_0 = -0.857^{+0.051}_{-0.042}$ and $w_a = -0.153^{+0.347}_{-0.356}$, consistent with a non-evolving or weakly evolving dark energy equation of state. The corresponding evolution of $w^{\rm CPL}(z)$, shown in 
Figure 4 of Ref.~\citep{Dong:2025ukl},
%Figure~\ref{wz-dong2025}, 
suggests that there is no crossing of the phantom divide ($w=-1$) 
within the explored redshift range of $z < 0.7$. 
%when only late-time probes are considered. 
The reconstructed equation of state remains close to $w=-1$ at earlier times and gradually evolves toward less negative values at low redshifts. This behavior is compatible with thawing quintessence scenarios, although
the CPL parametrization itself does not uniquely determine the underlying
scalar-field dynamics.

%---------------------------------------------------------------
%---------------------------------------------------------------
\subsection{From CPL Phenomenology to Quintessence Dynamics}\label{sec2-4}
%The results discussed above indicate a preference for $w>-1$ from both $w$CDM and CPL analyses (Sections~\ref{subsec:wCDM_AP} and~\ref{subsec:CPL_AP}) \textcolor{red}{within the late-time AP+BAO+SN analysis}, but no statistically significant preference for time variation of the equation of state (\textcolor{red}{marginalized} $w_a$ consistent with zero) once such variation is allowed for.  While such indications do not uniquely identify the underlying physical model, they motivate the exploration of physically well-motivated scalar-field scenarios with time-dependent dynamics.
The results discussed above indicate a preference for
$w>-1$ at low redshifts from both the $w$CDM
(AP+SDSS BAO+Pantheon) and CPL (AP+DESI BAO+Pantheon+) analyses
(Sections~\ref{subsec:wCDM_AP} and~\ref{subsec:CPL_AP}),
while the marginalized constraint on $w_a$
obtained from the latter combination remains consistent with zero.
While such indications do not uniquely identify the underlying 
physical model, they motivate the exploration of physically 
well-motivated scalar-field scenarios with time-dependent dynamics.

This choice of interface follows from the structure of
	the tomographic AP measurement and its public data product. As
	summarized in Section~\ref{subsec:AP_framework}, the AP likelihood was
	calibrated using the Horizon Run~4 and Multiverse $N$-body simulation
	suites~\citep{Kim:2015yma} for the $\Lambda$CDM and $w$CDM/CPL
	cosmologies considered by \citet{Dong:2023jtk,Dong:2025ukl}, rather than
	for scalar-field quintessence universes. The resulting joint
	AP+DESI-BAO+Pantheon+ SN Ia constraints are publicly available as the
	three-dimensional distribution $P_b(\Omega_m,w_0,w_a)$, not as a
	likelihood for arbitrary $H(z)$ or $w(z)$. A direct test of a given
	quintessence potential would therefore require a dedicated $N$-body
	calibration across that model's parameter space, repeated for each
	potential considered. We instead use $P_b(\Omega_m,w_0,w_a)$ as a fixed,
	externally calibrated data-driven interface through the CPL mapping.

Within this context, the CPL parametrization plays a central phenomenological role as an effective interface between observational constraints and scalar-field dark energy models. Its demonstrated ability to approximate a wide class of scalar-field equations of state and the corresponding distance--redshift relations, while maintaining a compact and well-controlled parameter space, makes CPL particularly well suited for this purpose.

From a theoretical perspective, quintessence models describe dark energy as a minimally coupled scalar field $\phi$ evolving under the influence of a potential $V(\phi)$. The equation of state $w_\phi$ is determined by the ratio of the kinetic and potential energy densities of the field and typically satisfies $-1 < w_\phi < 1$, allowing for rich late-time dynamics while remaining consistent with the observed accelerated expansion of the universe~\citep{Ratra:1987rm,Caldwell:1997ii,Copeland:2006wr,Frieman:2008sn}. In thawing quintessence scenarios, the scalar field remains effectively frozen by Hubble friction at early times, leading to $w_\phi \simeq -1$, and begins to evolve at late epochs as the Hubble rate decreases.

Motivated by the phenomenological evidence discussed above and by the proven efficacy of the CPL parametrization in capturing scalar-field dynamics, the primary goal of this work is to develop a systematic framework for constraining the parameter space of quintessence models. Rather than performing an independent Markov Chain Monte Carlo (MCMC) analysis
for each specific quintessence potential, we use CPL constraints derived from late-time geometric probes as an intermediate (bridge), data-driven step, and establish a direct and quantitative connection between observational dark energy reconstructions and the underlying dynamics of physically motivated quintessence potentials.

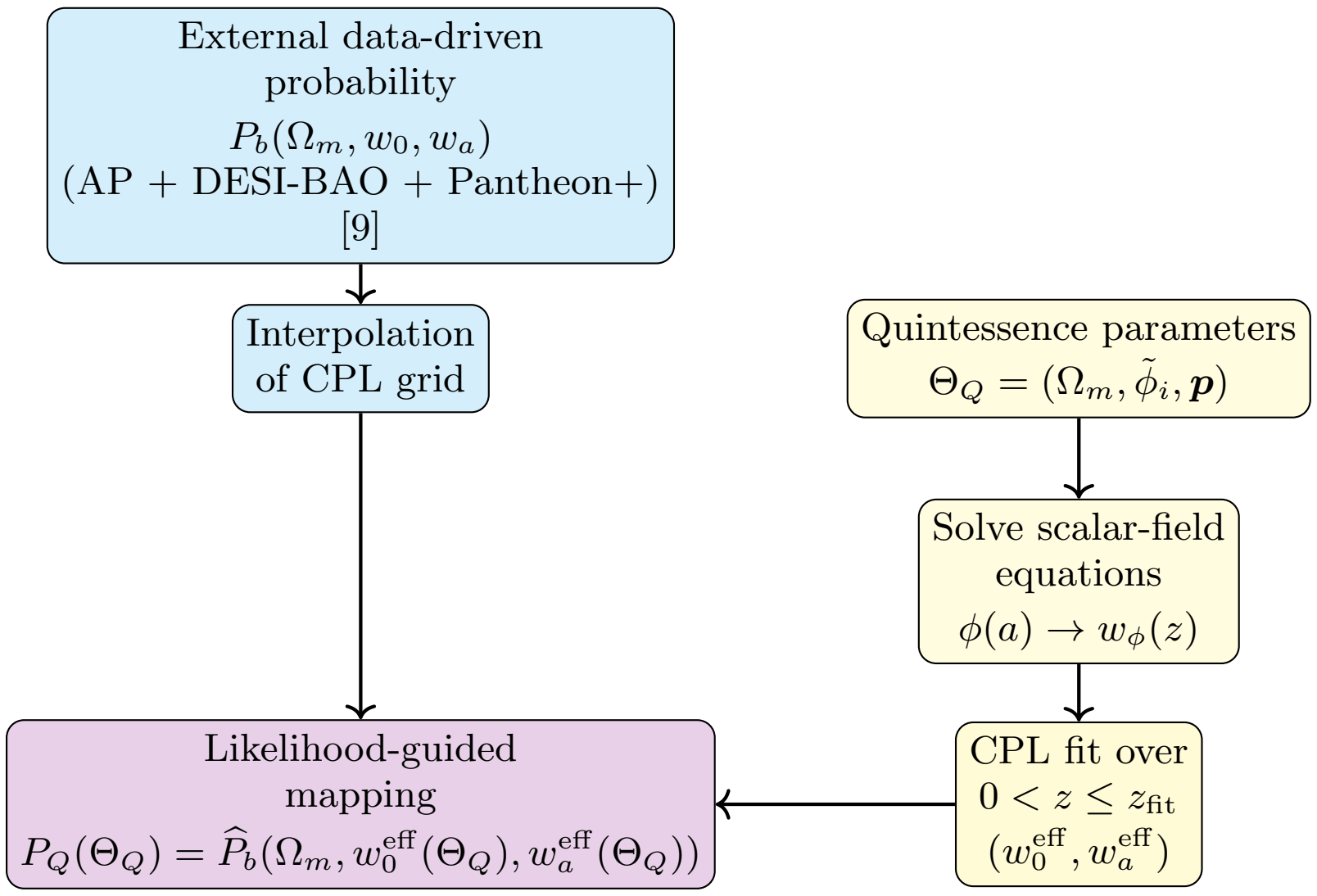
\begin{figure*}[t]
	\centering
	\begin{tikzpicture}[
		node distance=1.8cm,
		base/.style={draw, rectangle, rounded corners, align=center, font=\small},
		data/.style={base, fill=cyan!15},
		interp/.style={base, fill=cyan!15},
		quint/.style={base, fill=yellow!15},
		dynamics/.style={base, fill=yellow!15},
		cpl/.style={base, fill=yellow!20},
		weight/.style={base, fill=violet!18},
		output/.style={base, fill=red!15},
		arrow/.style={->, thick}
		]
		
		% Nodes
		\node[data] (data) {External data-driven\\ probability\\[2pt]
			$P_b(\Omega_m,w_0,w_a)$\\%Pantheon$^+$
			(AP + DESI-BAO + Pantheon+)\\
			\cite{Dong:2025ukl}};
		
		\node[interp] (interp) [below of=data] {Interpolation\\ of CPL grid};
		
		\node[quint] (quint) [right of=interp, xshift=4.0cm] {Quintessence parameters\\[2pt]
			$\Theta_Q=(\Omega_m,\tilde\phi_i,\boldsymbol{p})$};
		
		\node[dynamics] (dynamics) [below of=quint] {Solve scalar-field\\ equations\\[2pt]
			$\phi(a)\rightarrow w_\phi(z)$};
		
				\node[cpl] (cpl) [below of=dynamics] {CPL fit over\\ $0< z\le z_{\rm fit}$\\[2pt]
			$(w_0^{\rm eff},w_a^{\rm eff})$};
		
		\node[weight] (weight) [left of=cpl, xshift=-4.0cm] {Likelihood-guided\\ mapping\\[2pt]
			$P_Q(\Theta_Q)=\widehat{P}_b(\Omega_m,w_0^{\rm eff}(\Theta_Q),w_a^{\rm eff}(\Theta_Q))$};

		% Arrows
		\draw[arrow] (data) -- (interp);
		\draw[arrow] (interp) -- (weight);
		\draw[arrow] (quint) -- (dynamics);
		\draw[arrow] (dynamics) -- (cpl);
		\draw[arrow] (cpl) -- (weight);

	\end{tikzpicture}
	        \caption{Schematic overview of the likelihood-guided mapping framework.
		The external CPL distribution $P_b(\Omega_m,w_0,w_a)$, the only publicly available form of the tomographic AP+DESI-BAO+Pantheon+ likelihood, released solely on a grid over the CPL parameter space (see Section~\ref{sec2-4}), is interpolated and used as a data-driven interface.
		Quintessence models are evolved forward to effective CPL parameters, fitted over $0<z\le z_{\rm fit}$,
		which are then evaluated against the interpolated external CPL
		distribution to define an induced probability distribution over the
		fundamental model parameters.}
	\label{fig:mapping-schematic}
\end{figure*}

%Figure~\ref{fig:mapping-schematic} summarizes the full pipeline, from the externally constrained CPL posterior to the inferred posterior probability distribution over the quintessence parameter space.
%$P_Q$ is interpreted as an induced posterior-like probability that quantifies how well
%each quintessence realization reproduces the expansion history preferred by the external CPL constraints.
Figure~\ref{fig:mapping-schematic} summarizes the likelihood-guided
mapping framework. The externally derived CPL distribution is
interpolated into a continuous surface $\widehat{P}_b$, which provides
the data-driven interface with the quintessence parameter space. For
each realization $\Theta_Q$, we define the induced probability
\begin{equation}
P_Q(\Theta_Q)
\equiv
\widehat{P}_b\!\left[
\Omega_m,
w_0^{\rm eff}(\Theta_Q),
w_a^{\rm eff}(\Theta_Q)
\right],
\label{eq:PQ}
\end{equation}
and the maximum-probability realization as
\begin{equation}
\Theta_{Q,\mathrm{mp}}
\equiv \arg\max_{\Theta_Q} P_Q(\Theta_Q).
\label{eq:maximum-weight}
\end{equation}
%%%%%%%%%%%%%%%%%%%%%%%%%%%%%
Here, $P_Q$ is an induced probability rather than a likelihood evaluated
directly for the scalar-field model, and $\Theta_{Q,\mathrm{mp}}$
denotes the maximum-probability realization of the induced distribution, rather than a best-fit point from a direct, model-specific likelihood analysis.

The external distribution $P_b(\Omega_m,w_0,w_a)$ is derived
from  the joint tomographic AP+DESI BAO+Pantheon+ analysis of Ref.~\citep{Dong:2025ukl},  with likelihood $\mathcal L\propto e^{-\chi^2/2}$, and is supplied on a regular $90\times300\times300$ grid and evaluated here by linear interpolation, denoted $\widehat P_b$. The original CPL analysis adopted uniform priors over $\Omega_m\in[0.1,0.5]$, $w_0\in[-1.5,0]$, and $w_a\in[-3,2]$. The nonzero entries of the supplied distribution are confined to $0.17\leq\Omega_m\leq0.35$, $-1.17\lesssim w_0\lesssim-0.55$, and $-2.0\lesssim w_a\lesssim1.2$, entirely within these prior bounds. Thus, throughout the nonzero support of the supplied grid, $P_b$ is proportional to the original CPL likelihood, and the uniform CPL priors do not alter the relative weights assigned to quintessence realizations. The resulting induced constraints nevertheless depend on the priors and sampling measure adopted for the quintessence parameters $\Theta_Q$ (Table~\ref{tab:models}).
Valid quintessence realizations are assigned weights $P_Q$, normalized to unit sum. We report weighted means and obtain marginalized intervals and contours using GetDist~\citep{Lewis:2019xzd}. For the validation tests of Sec.~\ref{sub:dis}, the 68\% and 95\% regions are instead defined in the full parameter space by accumulating the weights of realizations ranked by $P_Q$. These results should therefore be interpreted as prior-dependent induced constraints rather than direct posterior constraints from a model-specific quintessence likelihood; the quoted 68\% and 95\% induced-probability regions are defined as regions enclosing the corresponding fractions of the total induced probability $P_Q$.

%----------------------------------------------
%\section{Dynamics and Numerical Integration of Quintessence Fields}
\section{Quintessence Dynamics and Models}
\label{sec:3}
To establish a physical connection between phenomenological late-time constraints in the CPL parameter space and the fundamental parameters of quintessence models, we explicitly solve the background dynamics of a minimally coupled scalar field.
%This step provides the dynamical backbone of the likelihood-guided mapping procedure introduced in Section~\ref{subsec:reweighting}.
 For each choice of quintessence parameters
$\Theta_Q\equiv(\Omega_m,\tilde\phi_i,\boldsymbol{p})$, where $\boldsymbol{p}$ denotes the
parameters of the potential ($\lambda$, $f$, or $n$; Table~\ref{tab:models}), we numerically integrate the background
equations governing the scalar field and the cosmic expansion. 
The resulting evolution of the equation of state $w_\phi(a)$ is then compressed
into an effective CPL description and used in the likelihood-guided mapping
procedure shown in Figure~\ref{fig:mapping-schematic}.
%described in Section~\ref{subsec:reweighting}.
% This yields a self-consistent mapping from fundamental model parameters to the effective CPL description used in our likelihood-guided weighting.
%--------------------------------------
We assume a spatially flat Friedmann--Robertson--Walker universe with metric
$ds^2 = - dt^2 + a^2(t)\, d\vec{x}^{\,2}$,
and consider a minimally coupled scalar field with action
\begin{equation}
\mathcal{S}=\int d^4x\,\sqrt{-g}\left[
\frac{M_p^2}{2}R
-\frac12 \partial_\mu\phi\,\partial^\mu\phi
- V(\phi)
+ \mathcal{L}_m
\right],
\end{equation}
where $M_p=(8\pi G)^{-1/2}$ and $\mathcal{L}_m$ denotes the matter Lagrangian.
Variation with respect to $\phi$ yields the Klein--Gordon equation,
\begin{equation}
\ddot{\phi}+3H\dot{\phi}+\frac{dV}{d\phi}=0,
\label{eq:KG}
\end{equation}
while the energy density and pressure of the scalar field are given by
\begin{equation}
\rho_\phi = \frac{1}{2}\dot{\phi}^2 + V(\phi), \qquad
p_\phi = \frac{1}{2}\dot{\phi}^2 - V(\phi).
\end{equation}
The corresponding equation-of-state parameter is therefore
\begin{equation}
w_\phi = \frac{p_\phi}{\rho_\phi}
= \frac{\dot{\phi}^2 - 2V(\phi)}{\dot{\phi}^2 + 2V(\phi)}.
\end{equation}

The expansion rate is governed by the Friedmann equation,
\begin{equation}
H^2 = \frac{1}{3M_p^2}\left(\rho_m + \rho_\phi\right),
\qquad \rho_m \propto a^{-3}.
\end{equation}
For numerical convenience, we rewrite the system using the scale factor as the independent variable, $d/dt = aH\, d/da$.
By introducing dimensionless quantities,
\begin{equation}
E(a)\equiv \frac{H(a)}{H_0}, \qquad
\tilde{\phi}\equiv \frac{\phi}{M_p}, \qquad
\tilde V(\tilde\phi)\equiv \frac{V(\phi)}{H_0^2 M_p^2},
\end{equation}
the background equations become
\begin{equation}
E(a)^2 =
\frac{6\Omega_m a^{-3} + 2\tilde V(\tilde{\phi})}
{6 - a^2 \tilde{\phi}'^{\,2}},
\label{eq:Ea}
\end{equation}
and
\begin{equation}
\tilde{\phi}'' +
\left(\frac{4}{a}+\frac{E'}{E}\right)\tilde{\phi}'
+\frac{1}{a^2 E^2}\frac{d\tilde V}{d\tilde\phi} = 0,
\label{eq:KG_a}
\end{equation}
where primes denote derivatives with respect to $a$.
%----------------------------------------------------

\begin{table*} 
    \caption{Quintessence potentials considered in this work and the adopted priors. The potential normalization is fixed by $\Omega_{\phi,0}=1-\Omega_{m,0}$ (equivalently $E(a=1) = 1 $).}
    \label{tab:models}
	\centering
			\begin{tabular}{|l|l|l|l|}
		\hline
			Model & Potential $\tilde V(\tilde\phi)$ & Free parameters & Prior ranges (flat)\\
		\hline
		All models & & $\Omega_m$ & $\Omega_m\in[0.23,0.36]$ \\
		\hline
		%Exponential & $V_0\,e^{-\lambda\tilde\phi}$ & $\tilde\phi_i,\lambda$ & $\tilde\phi_i\in[-20,10]$, $\lambda\in[0,5]$ \\
        Exponential & $V_0\,e^{-\lambda\tilde\phi}$ & $\lambda$ & $\lambda\in[0,5]$; $\tilde\phi_i=0$ (fixed, degenerate with $V_0$) \\
        \hline
	       % PNGB (axion-like) & $V_0[1+\cos(\tilde\phi/f)]$ & $\tilde\phi_i,f$ & $\tilde\phi_i\in[0,\pi f]$, $f\in[0.01,20]$ \\
       PNGB (axion-like) & $V_0[1+\cos(\tilde\phi/f)]$ & $\theta_i\equiv\tilde\phi_i/f,\ f$ & $\theta_i\in[0,\pi]$, $f\in[0.01,20]$ \\
        \hline
		IPL & $V_0\,\tilde\phi^{-n}$ & $\tilde\phi_i,n$ & $\tilde\phi_i\in(0,6]$, $n\in[0,6]$ \\
		\hline
	\end{tabular}

\end{table*}
%----------------------------------------------------------
To integrate the second-order differential Equation~\ref{eq:KG_a}, two initial conditions $(\tilde{\phi}_i,\tilde{\phi}'_i)$ must be specified at an early time.  %We assume that the scalar field is subdominant and its evolution is strongly suppressed by Hubble friction at early times. Under this condition, the dynamics are well described by the slow-roll approximation, in which the second derivative term $\ddot{\phi}$ in Equation~\ref{eq:KG} can be neglected. Consequently, the initial condition for the derivative of the field is approximated as follows
We assume that the scalar field is dynamically subdominant and its evolution is strongly suppressed by Hubble friction at early times, i.e., during the radiation- or matter-dominated era. Under these conditions, the slow-roll approximation is applicable, allowing the second-derivative term $\ddot{\phi}$
 in Equation~\ref{eq:KG} to be neglected. Consequently, the initial derivative of the field is approximated as
\begin{equation}
\tilde{\phi}'(a_i)\simeq
-\frac{1}{3a_i E(a_i)^2}
\left.\frac{d\tilde V}{d\tilde\phi}\right|_{a_i},
\end{equation}
with $\tilde{\phi}(a_i)=\tilde{\phi}_i$ treated as a free parameter, where $a_i=10^{-3}$. Writing the potential as $\tilde V(\tilde\phi)=V_0\,v(\tilde\phi)$, the overall normalization $V_0$ is determined using a shooting method by enforcing the flatness condition $E(a=1)=1$.
This uniquely fixes the potential normalization for each choice of
$(\Omega_m,\tilde\phi_i,\boldsymbol{p})$, so $V_0$ is treated as a derived parameter in our numerical analysis. 
Each model is sampled on a regular grid, uniformly in its
independent parameters, i.e.\ with flat priors over the ranges of
Table~\ref{tab:models}; grid points for which the shooting method finds no
solution with $E(a{=}1)=1$ are excluded.

Quintessence models are commonly divided into freezing and thawing classes.
While freezing models evolve toward $w_\phi\simeq -1$ at late times, thawing
models remain close to $w_\phi\simeq -1$ in the past and only begin to evolve
recently. 
The space of possible quintessence potentials is
extremely broad, including power-law and inverse power-law forms, exponential
potentials, axion-like (PNGB) models, trigonometric functions, and many other
possibilities~\cite{Wolf:2023uno}.
Different choices of $V(\phi)$ correspond to distinct realizations of the
microphysics driving cosmic acceleration and lead to qualitatively different
late-time behaviors of the dark energy equation of state
(see, e.g., reviews in \cite{Ratra:1987rm,Steinhardt:1999nw,Copeland:2006wr,Frieman:2008sn}).
%In the present analysis, 
In the next section, we investigate a set of theoretically well-motivated quintessence potentials commonly studied in the literature, summarized in
Table~\ref{tab:models} in detail, focusing on their dynamical properties and how they map onto the effective CPL parameter space.

Our goal is not to exhaust the full landscape of quintessence models, but rather to demonstrate how physically distinct scalar-field dynamics map onto the same phenomenological CPL description when constrained by tomographic Alcock--Paczy\'{n}ski data.
For each model, the resulting scalar-field dynamics defines a deterministic mapping from the fundamental parameters to the effective CPL parametrization used in the likelihood-guided inference.\\
To provide a single-number summary of the scalar-field
	evolution over the tomographic-AP redshift range, we define
	\begin{equation}
		w_{\rm eff}\equiv
		\frac{\displaystyle\int_0^{z_{\max}} w_\phi(z)W(z)\,dz}
		{\displaystyle\int_0^{z_{\max}} W(z)\,dz},
		\qquad
		W(z)\equiv\Omega_\phi(z)E^{-2}(z),
		\label{weff-all}
	\end{equation}
	where $z_{\max}=0.7$. The weight gives greater importance to epochs
	when the scalar field contributes more strongly to the background
	expansion, but is not intended as a unique or optimal sensitivity
	kernel for the AP observable. We emphasize that $w_{\rm eff}$ is used
	only as a descriptive summary and does not enter the likelihood-guided mapping, which is based exclusively on the fitted effective CPL parameters $(w_0^{\rm eff},w_a^{\rm eff})$. 
Since the external distribution $P_b$ is available only in the CPL parameter
space $(\Omega_m,w_0,w_a)$, we characterize each scalar-field history
$w_\phi(a)$ by an effective CPL form,
$w_{\rm CPL}(a)=w_0^{\rm eff}+w_a^{\rm eff}(1-a)$, with parameters obtained by
unweighted least squares,
\begin{equation}
(w_0^{\rm eff},w_a^{\rm eff})
=\underset{w_0,w_a}{\arg\min}
\sum_{k=1}^{N_{\rm fit}}
\left[w_\phi(a_k)-w_0-w_a(1-a_k)\right]^2,
\label{eq:cpl-fit}
\end{equation}
%where the $N_{\rm fit}=400$ nodes $a_k$ are uniformly spaced over $1/(1+z_{\rm fit})\le a_k\le1$, with $z_{\rm fit}=1$ (i.e.\ $0\le z\le1$).
where $N_{\rm fit}$ denotes the number of nodes $a_k$,
uniformly spaced over $1/(1+z_{\rm fit})\leq a_k\leq 1$,
with $z_{\rm fit}=1$ (i.e., $0\leq z\leq 1$).
In this analysis, we adopt $N_{\rm fit}=400$. 
This interval contains the tomographic AP range ($z\lesssim0.7$) as well as
most of the Pantheon+ supernovae and the low-redshift DESI BAO measurements.
The fit is a simple projection onto the CPL basis, independent of any choice
of observational covariance and applied identically to all models; its
robustness against alternative intervals, sampling schemes, and a
covariance-weighted fit is assessed in Sec.~\ref{sub:dis}. Note that
$z_{\rm fit}$ is distinct from $z_{\max}=0.7$ in Eq.~(\ref{weff-all}), which
defines only the descriptive quantity $w_{\rm eff}$ and does not enter the
mapping.

%------------------------------------------------------------
\subsection{Exponential Potential}
\label{sec:exp}
%------------------------------------------------------------
%%%%%%%%%%%%%%%%%%%%%%%%%%%%%%% 
\begin{figure} 
\centering 
\includegraphics[width=7cm]{ 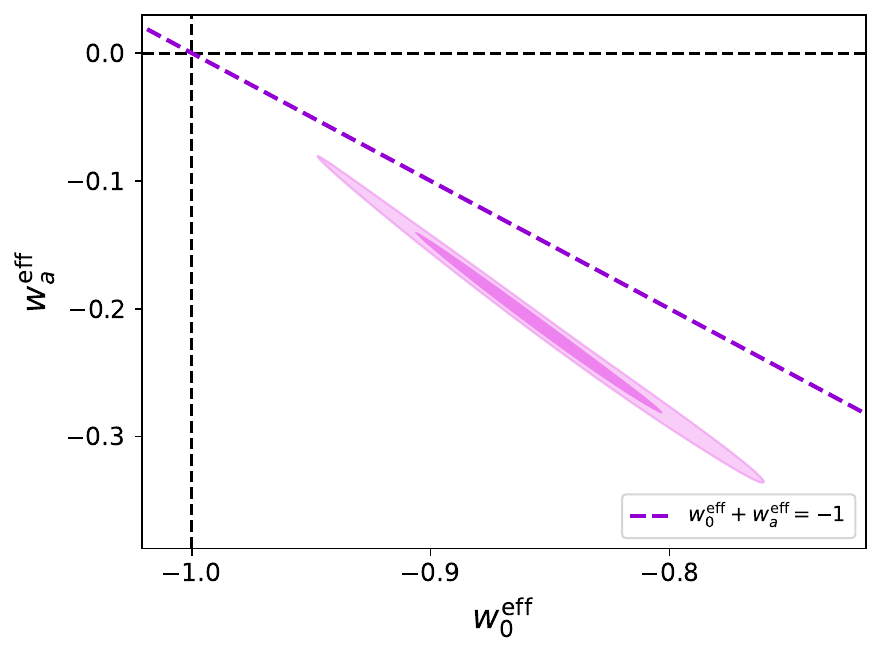}
\caption{Induced likelihood consistency regions in the effective CPL plane $(w_0^{\rm eff}, w_a^{\rm eff})$ for the exponential quintessence model. The contours enclose 68\% and 95\% of the total induced
probability $P_Q$. The direction and width of the narrow, elongated locus
reflect the restricted CPL trajectories allowed by the scalar-field dynamics,
while its position and extent along this direction are determined by the
observational weighting $\widehat P_b$ and the adopted priors (Table~\ref{tab:models}); this is consistent with
the generic quintessence trajectories discussed by
\citet{Marsh:2014xoa} and the phenomenological mapping of thawing models
presented by \citet{Shlivko:2024llw}.}
  \label{w0wa-exp} 
\end{figure}
%%%%%%%%%%%%%%%%%%%%%%%%%%%%%%%%%%
As the first example, we consider the exponential potential
\begin{equation}
\tilde V(\tilde\phi)=V_0\,e^{-\lambda \tilde\phi},
\end{equation}
characterized by the dimensionless slope parameter $\lambda$.
Exponential potentials arise naturally in a wide range of high-energy theories, including supergravity and string-motivated constructions, and provide a useful benchmark for studying dynamical dark energy.\\
 For the exponential potential, a constant shift in the scalar field, $\tilde\phi_i\to\tilde\phi_i+c$, can be absorbed into a redefinition of the potential amplitude, $V_0\to V_0e^{\lambda c}$. Consequently, the initial field value $\tilde\phi_i$ is degenerate with $V_0$ and does not independently affect the background evolution. We therefore fix $\tilde\phi_i=0$ and sample only $(\Omega_m,\lambda)$ on a uniform grid, avoiding redundant realizations of the same expansion history. The normalization $V_0$ is determined by imposing $E(a=1)=1$.

For each sampled point $(\Omega_m,\lambda)$, we numerically solve Eqs.~\ref{eq:Ea}--\ref{eq:KG_a} to obtain the equation-of-state evolution $w_\phi(a)$, which is then fitted over $0<z\le z_{\rm fit}$ (Eq.~\ref{eq:cpl-fit}) using the CPL parametrization, $w_\phi(a)\approx w_0^{\rm eff}+w_a^{\rm eff}(1-a)$. We subsequently assign the induced probability $P_Q$ by evaluating the external CPL distribution at the corresponding point $(\Omega_m,w_0^{\rm eff},w_a^{\rm eff})$. Figure~\ref{w0wa-exp} shows the resulting %weighted 
constraints in the $(w_0^{\rm eff}, w_a^{\rm eff})$ plane. 
The scalar-field realizations populate only a restricted subset of the
broader phenomenological CPL parameter space. This behavior is
consistent with the general expectation that physically motivated
quintessence models occupy restricted regions in phenomenological
parameter space, reflecting the restrictions imposed by
canonical scalar-field dynamics, such as smooth evolution and
positive-definite kinetic and potential energies. As a result, quintessence models do not populate the full CPL parameter space, but instead lie along well-defined directions within it. These directions are set by the dynamics, whereas the position and extent of the 68\% and 95\% regions along them are determined by the observational weighting and the adopted priors (Table~\ref{tab:models}).
Our results are consistent with the generic quintessence trajectories identified in Figure 1 of \citet{Marsh:2014xoa}, as well as with the phenomenological mapping of thawing models discussed in Figure 3 of \citet{Shlivko:2024llw}.%(see Figure~\ref{w0wa-exp1})

\begin{figure} 
\centering
\includegraphics[width=7cm]{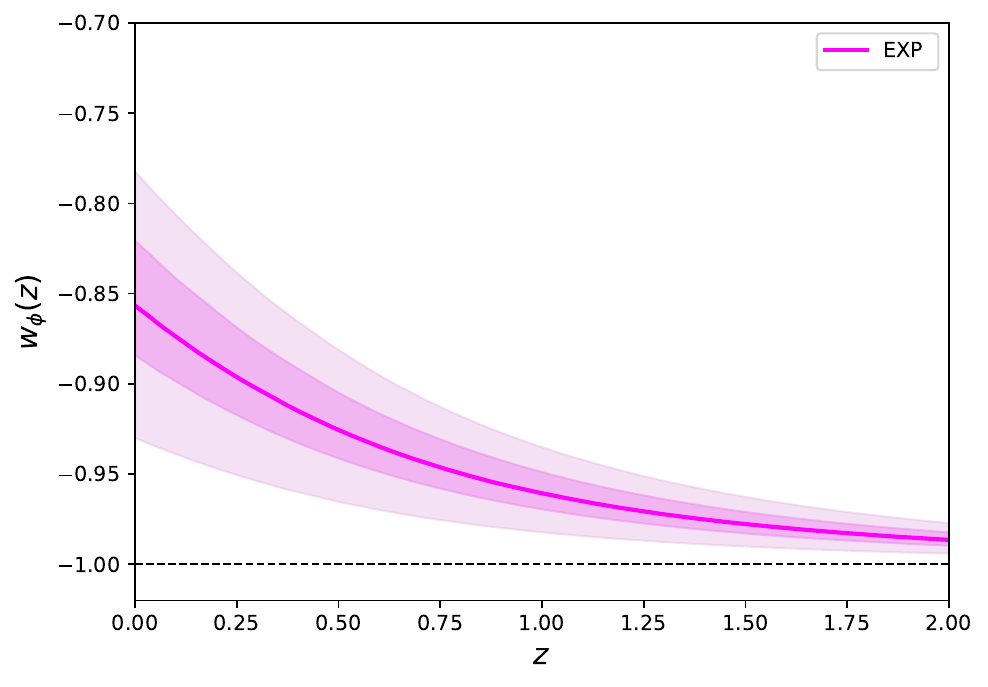}
%\caption{ Evolution of the equation-of-state parameter $w_\phi(z)$ with the 68\% and 95\% confidence regions for the exponential quintessence model listed in Table \ref{tab:exp}. The late-time dominance of the potential energy leads to $w_\phi \gtrsim-1$, consistent with a thawing dark energy scenario. }
\caption{Evolution of the scalar-field equation of state $w_\phi(z)$
for the exponential quintessence model. The shaded regions enclose 68\% and 95\% of the induced probability. The curves illustrate the
thawing behavior of the model over the redshift range relevant to the
tomographic AP analysis.}
 \label{wphi-exp}
\end{figure}

We show that the equation-of-state parameter $w_\phi(z)$ in Figure~\ref{wphi-exp} exhibits a clear thawing behavior--approaching $w \simeq -1$ at high redshift and evolving towards less negative values at late times. 
%Interestingly, despite the thawing behavior of the $w_\phi(z)$, corresponding effective CPL parameters in Figure~\ref{w0wa-exp} lie predominantly in the region $w_0^{\mathrm{eff}} > -1$ and $w_0^{\mathrm{eff}} + w_a^{\mathrm{eff}} < -1$. Naively, within the CPL parametrization, this region is often interpreted as indicating a crossing of the phantom divide ($w = -1$) at early times, which would imply a violation of the null energy condition. 
Interestingly, despite the thawing behavior of the $w_\phi(z)$,
corresponding effective CPL parameters in Figure~\ref{w0wa-exp} lie
predominantly in the region $w_0^{\mathrm{eff}} > -1$ and $w_0^{\mathrm{eff}}
+ w_a^{\mathrm{eff}} < -1$. We emphasize that
	$(w_0^{\rm eff},w_a^{\rm eff})$ is only an approximate, compressed
	representation of the true history $w_\phi(z)$, not a physically
	equivalent description of it; consequently, naively reading
	this approximation at face value, and within the CPL parametrization,
this region is often interpreted as indicating a crossing of the
phantom divide ($w = -1$) at early times, which would imply a violation
of the null energy condition.

However, as emphasized by \cite{Shlivko:2024llw}, this apparent tension is an artifact of the CPL mapping rather than a physical feature of the underlying model. In particular, cosmological observables depend primarily on the expansion history $H(z)$, and different functional forms of $w(z)$ can yield nearly identical observational signatures while corresponding to very different physical behaviors. When the mapping is performed by matching $H(z)$, thawing quintessence models that satisfy the null energy condition at all redshifts are naturally projected onto this same sector of the $(w_0, w_a)$ plane. 
%Therefore, the location of the confidence region should not be interpreted as evidence for phantom crossing,
Therefore, the location of the induced likelihood consistency
region should not be interpreted as evidence for phantom crossing,
 but rather as a manifestation of the intrinsic degeneracy and limited descriptive power of the CPL parametrization when applied to physically motivated scalar-field models.

%\textcolor{blue}{This apparent tension between the effective CPL description and the underlying scalar-field solution is precisely what we quantify directly,	for all three models considered in this work, in Figure~\ref{fig:wz-comparison} of Section~\ref{sub:dis}, where the exact	$w_\phi(z)$ history is compared directly against its own effective-CPL	reconstruction $w_{\rm CPL}(z)=w_0^{\rm eff}+w_a^{\rm eff}(1-a)$ over the	tomographic-AP redshift window.} 

\begin{figure}
\centering
\includegraphics[width=7cm]{ 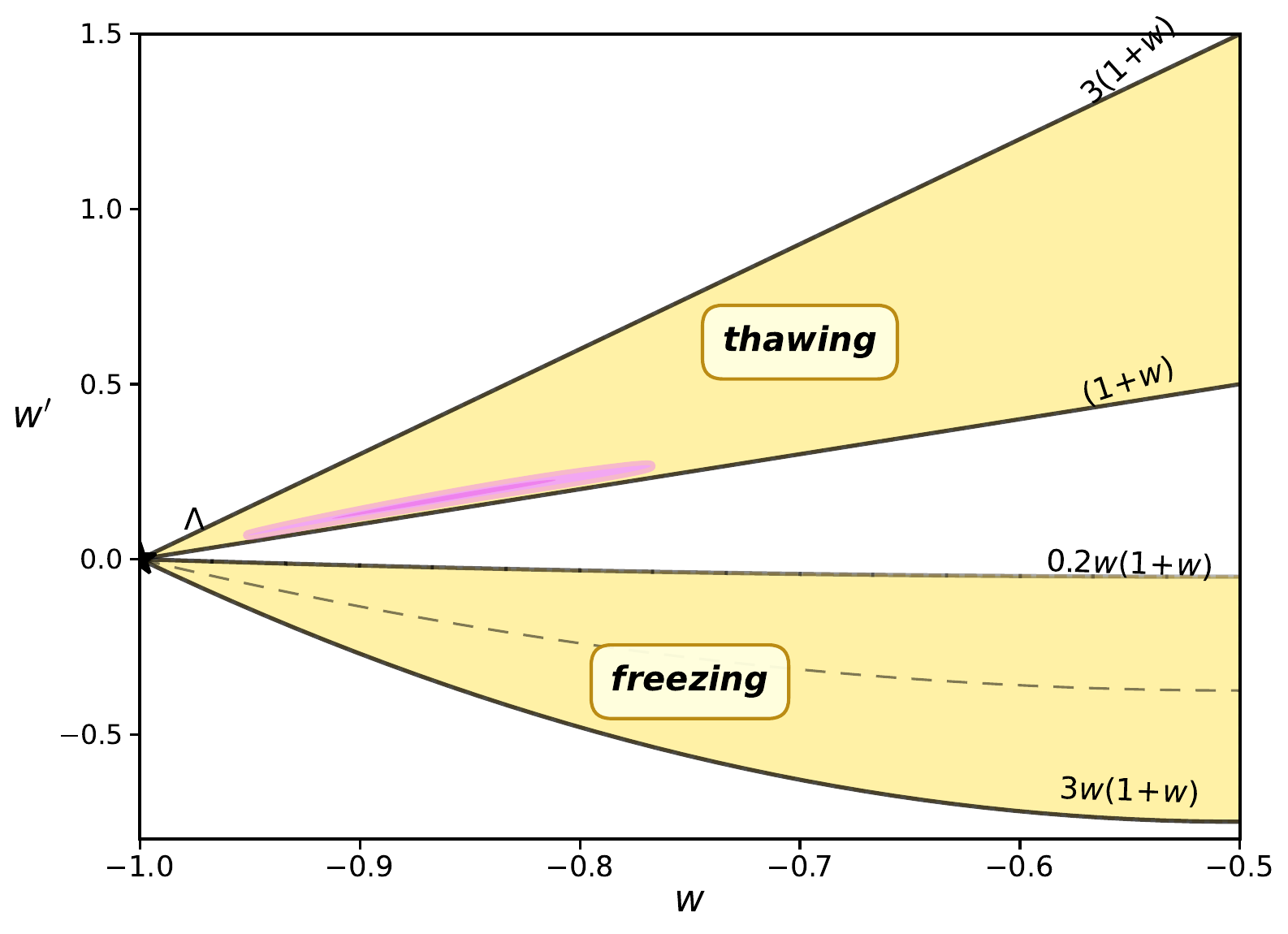}
\caption{Phase-space diagram in the $(w,w')$ plane.
Shaded regions indicate the theoretically predicted parameter space for
thawing ($w'>0$) and freezing ($w'<0$) quintessence models
\citep{Caldwell:2005tm}.
Purple contours show the exponential quintessence solutions obtained in
this work, which consistently occupy the thawing region.}\label{wphi-wphip-lidel-exp} 
\end{figure}

As an additional consistency check, we project the model realizations onto the $(w, w')$ plane, where $w' \equiv dw/d\ln a$, as shown in Figure~\ref{wphi-wphip-lidel-exp}. All realizations lie within the thawing region and satisfy the characteristic bounds $1 + w \leq w' \leq 3(1 + w)$ derived for canonical scalar fields by \citet{Caldwell:2005tm}.

\begin{figure} 
	\centering
	\includegraphics[width=7cm]{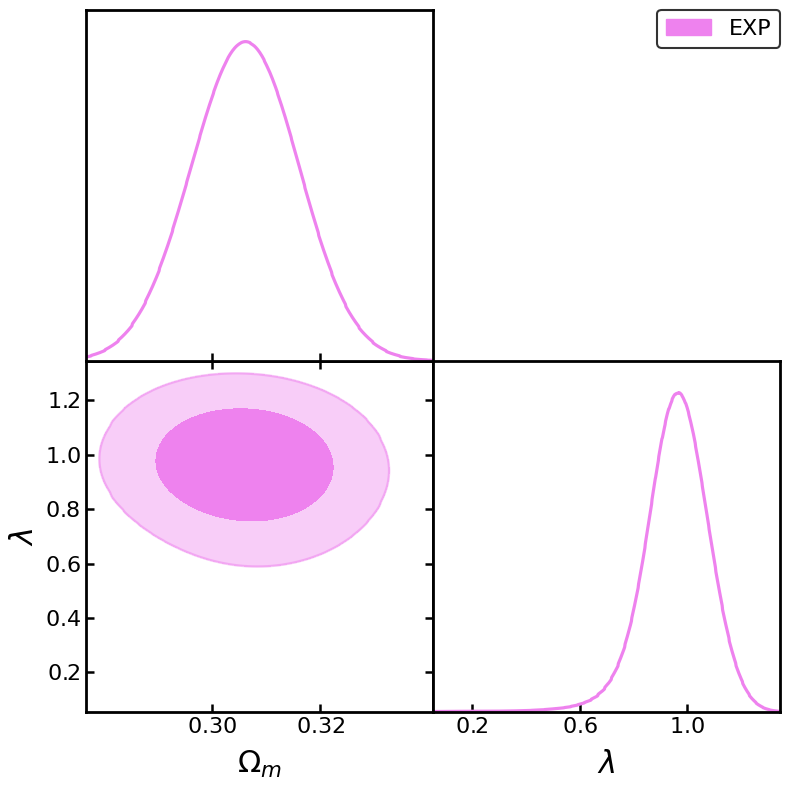}% om-w0-wa-exp}
%	\caption{
%	Likelihood-guided $68\%$ and $95\%$ constraints on the parameters of the
%	exponential quintessence model.
%	The contours show the posterior-density regions obtained by mapping
%	scalar-field solutions to effective CPL parameters and weighting them
%	with the external tomographic AP likelihood.
%}
\caption{Projected 68\% and 95\% induced likelihood
consistency regions for the exponential quintessence parameters,
obtained from the induced probability $P_Q$ defined in
Section~\ref{sec2-4}.}
\label{omw0wa-exp}
\end{figure}

This highlights an important point: 
%although the CPL parametrization provides a convenient phenomenological description of the expansion history, it does not faithfully encode the underlying field dynamics. In contrast, the $(w, w')$ phase space serves as a physically motivated diagnostic that directly traces the dynamical evolution of the scalar field.
while the effective CPL parameters may suggest behavior commonly associated with phantom crossing, the $(w, w')$ analysis clearly demonstrates that exponential model remains within the thawing regime and satisfies the null energy condition at all redshifts. This confirms that the apparent phantom-like features arise from degeneracies inherent in the CPL mapping, rather than from any genuine physical violation of fundamental energy conditions.
%---------------------------------
%%%%%%%%%%%%%%%%%%%%%%%%%%%%%%%%%%%% 
%%%%%%%%%%%%%%%%%%%%%%%%%%%%%%%%%%%%%%%%%%%
%%%%%%%%%%%%%%%%%%%%%%%%%%%%%%%%%%%
The induced-probability parameter estimates are summarized in Table~\ref{tab:exp} and Figure \ref{omw0wa-exp}.
We emphasize that we do not perform a direct MCMC-based parameter
inference at this stage.
For the scalar-field-dominated exponential attractor,
$w_\phi = -1 + \lambda^2/3$ in the regime where the field dominates the
energy density \citep{Copeland:1997et, Sahni:1999qe}, so accelerated expansion requires
$\lambda^2 < 2$.

%Our inferred value $\lambda = 0.96^{+0.14}_{-0.11}$ lies within this canonical accelerating-attractor regime and is therefore compatible withnlate-time accelerated expansion.
Our inferred value of $\lambda=0.96^{+0.11}_{-0.10}$ lies within the regime $\lambda^2<2$ that permits an accelerating scalar-field-dominated exponential attractor, and is consistent with the late-time accelerated expansion obtained in our numerical solutions.
%numerically consistent with recent observational constraints.
It is also consistent with the recent analysis of \citet{Maki:2026zrn}, who studied the same single-field exponential potential and derived the relation between $\lambda$ and the present-day equation of state $w_{\phi0}$ required for a realistic cosmological history. Their Figure~1 shows that viable solutions occupy a narrow trajectory in the $(\lambda,w_{\phi0})$ plane, with $\lambda\sim1$ corresponding to $w_{\phi0}$ close to $-1$, in qualitative agreement with the thawing solutions obtained in our analysis. They further derived an analytical upper bound $\lambda<1.94$ for the current accelerated expansion, assuming $\Omega_{\phi0}=0.685$, within which our constraint comfortably lies.
Our result is also numerically consistent with direct observational analyses. For example, \citet{Akrami:2025zlb} reported   $\lambda = 0.698\pm 0.187$ for a spatially flat universe and $\lambda = 0.722\pm0.195$ when spatial curvature is allowed using a combination of cosmological probes. While more general multi-field extensions have shown that collective scalar dynamics can effectively soften the potential slope and support late-time acceleration, for example, \cite{Alestas:2025syk} investigated a two-field quintessence scenario with a double-exponential potential, $V(\phi,\chi) = V_0 e^{-\lambda_\phi \phi}+ V_0 e^{-\lambda_\chi \chi}$ and obtained $\lambda_\phi = 1.026 \pm 0.547 $, $\lambda_\chi = 0.962\pm 0.546$.
%, and $\lambda_{\rm eff} = 0.488 \pm 0.255$. 
This result is consistent with expectations from higher-dimensional
theories, which generally predict slopes of order 1. At the
68.3 \% credible interval, the marginalized posterior mean $\lambda_\phi \sim \lambda_\chi \sim 1 \pm 0.55$.
%So, the value of $\lambda$ inferred in this work is therefore fully consistent with existing phenomenological and observational constraints, providing a further consistency check on the ability of the likelihood-guided mapping framework to connect late-time geometric information with physically motivated quintessence models.
Therefore, the value of $\lambda$ inferred in this work is numerically compatible, within the quoted uncertainties, with previous phenomenological and observational studies despite differences in the adopted datasets, cosmological assumptions, priors, and statistical methodologies. This agreement provides an additional consistency check on the ability of the likelihood-guided mapping framework to relate late-time geometric information to physically motivated quintessence models.

\begin{figure*} 
\centering
\includegraphics[width=5.8cm]{ 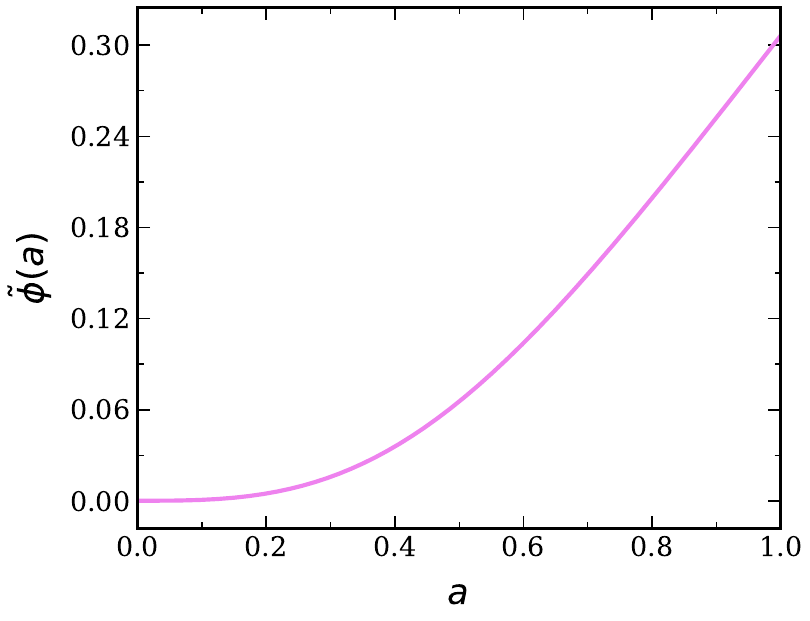}
\includegraphics[width=5.8cm]{ 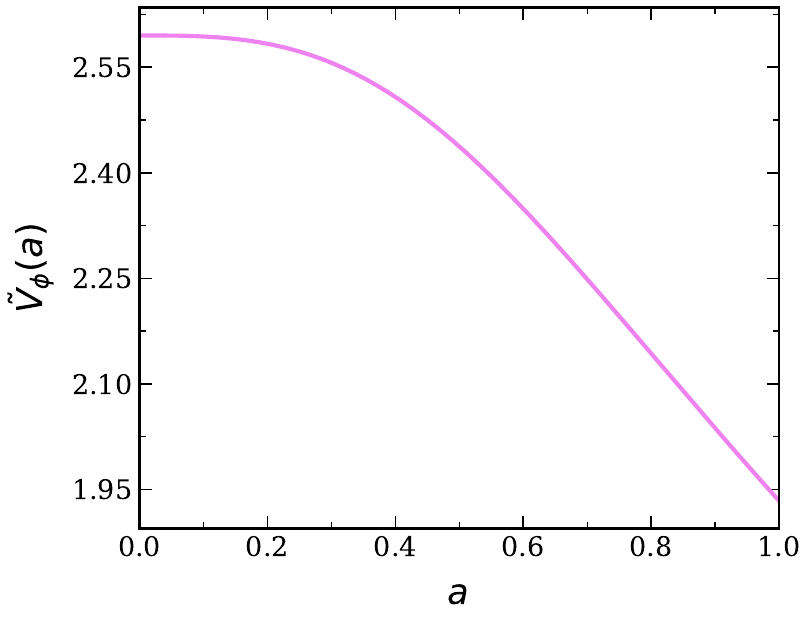}
\includegraphics[width=5.8cm]{ 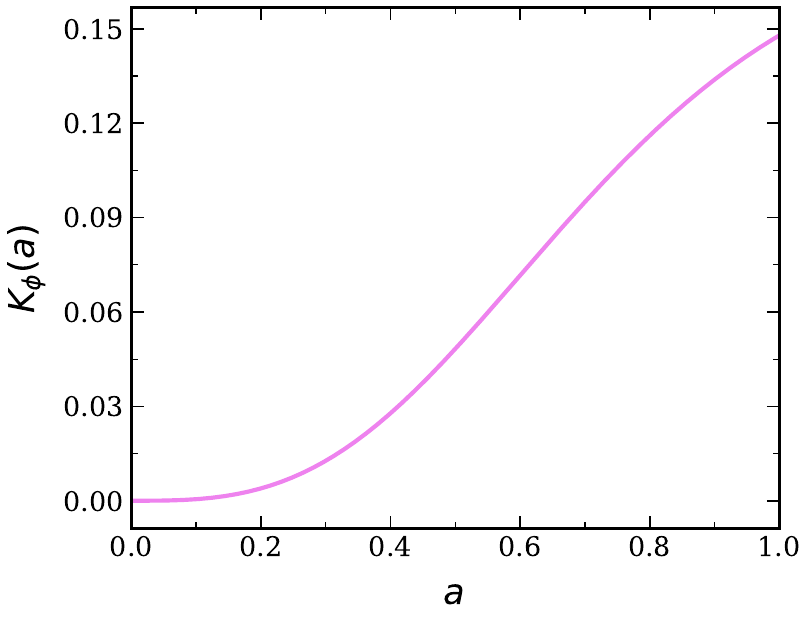} 
\caption{Evolution of the background quantities for the exponential quintessence model %at the maximum-probability realization of Table~\ref{tab:exp}.
at the induced-probability
mean parameters reported in Table~\ref{tab:exp}. From left to right: the scalar field
$\tilde{\phi}(a)$, potential energy $\tilde{V}_\phi(a)$, and kinetic
energy $K_\phi(a)$. The increasing kinetic-to-potential ratio toward
late times drives the departure of $w_\phi$ from $-1$ shown in
Figure~\ref{wphi-exp}.} \label{background-exp}
\end{figure*}

%Finally, we find $\tilde\phi_i=-6.2^{+6.3}_{-5.6}$.This value is physically allowed, since the absolute normalization and sign of $\phi$ are not observable, and the dynamics depend only on the shape of the potential and its derivatives.\\
Figure~\ref{background-exp} shows the evolution of the background
quantities for the exponential quintessence model evaluated
at the induced-probability mean parameters reported in Table~\ref{tab:exp}.
%with the parameters of the maximum-probability realization. 
The scalar field remains
potential-energy dominated throughout the evolution. At early times the
kinetic contribution is strongly suppressed by Hubble friction, giving
$w_\phi \simeq -1$. As the field begins to thaw at late times, its kinetic
energy gradually increases relative to the potential energy, causing
$w_\phi$ to evolve away from $-1$ toward less negative values while the
potential energy remains dominant, consistent with the thawing behavior
shown in Figure~\ref{wphi-exp}.
%%%%%%%%%%%%%%%%%%%%%%%%%%%%%%%%%%%%%%%%%%%%%%%%%%%%%%%%%%%%%%%%%%
%%%%%%%%%%%%%%%%%%%%%%%%%%%%%%%%%%%%%%%%%%%%%%%%%%%%%%%%%%%%%%%%%%%%%%%%%%%%%%%%%%%%%%%%%%%%%%%%%%%%%%%%%%%%%%%%%%%%%%%%%%%%%%%%%%
\begin{table}%[ht]
\caption{Induced-probability mean values for the
exponential quintessence model. The reported intervals enclose
68\% of the corresponding induced probability $P_Q$.}
\label{tab:exp}
	\centering
	\begin{tabular}{|l|c|}
		\hline
		Parameter & Mean $\pm$68\% interval  \\
		\hline
				{\boldmath$\Omega_m$} & $0.3061\pm 0.0088$\\
		\hline
		{\boldmath$\lambda$} & $0.96^{+0.11}_{-0.10}$\\
		\hline
		{\boldmath$w_0^{\rm eff}$} & $-0.853\pm 0.036$\\
		\hline
		{\boldmath$w_a^{\rm eff}$} & $-0.214\pm 0.048$\\
		\hline
		{\boldmath$w_{\phi,0}$} & $-0.855\pm 0.035$\\
		\hline
		{\boldmath$w_{\rm eff}$} & $-0.894\pm 0.026$\\
		\hline
	\end{tabular}
\\[2pt]\footnotesize $\tilde\phi_i$ is fixed to $0$, since it is degenerate with $V_0$ (Sec.~\ref{sec:exp}).
\end{table}
%%%%%%%%%%%%%%%%%%%%%%%%%%%%%%%%%%%% 

%%%%%%%%%%%%%%%%%%%%%%%%%%%%%%%%%%%PNGB
\subsection{The Pseudo-Nambu--Goldstone Boson (PNGB) Quintessence Model}
\label{sec:pngb}
A well-motivated class of  quintessence models is provided by axion-like
scalar fields, commonly referred to as Pseudo-Nambu--Goldstone Bosons (PNGBs).
These models arise when a global shift symmetry is spontaneously broken and
subsequently softly broken, leading to a periodic scalar-field potential that is
naturally protected against large radiative corrections.
This symmetry protection makes PNGB quintessence theoretically appealing and
has motivated extensive studies in the contexts of late-time cosmic
acceleration, axion cosmology, and dark-sector physics
\citep{HILL1988253,Frieman:1995pm,Caldwell:2005tm,Frieman:2008sn,Marsh:2015xka,Smer-Barreto:2015pla}.\\
%%%%%%%%%%
\begin{figure} 
	\centering
	\includegraphics[width=7cm]{ 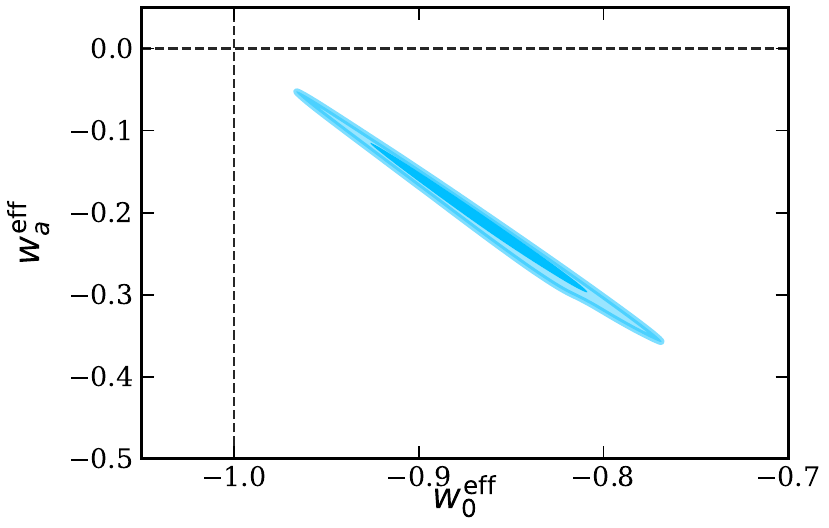}
	\includegraphics[width=7cm]{ 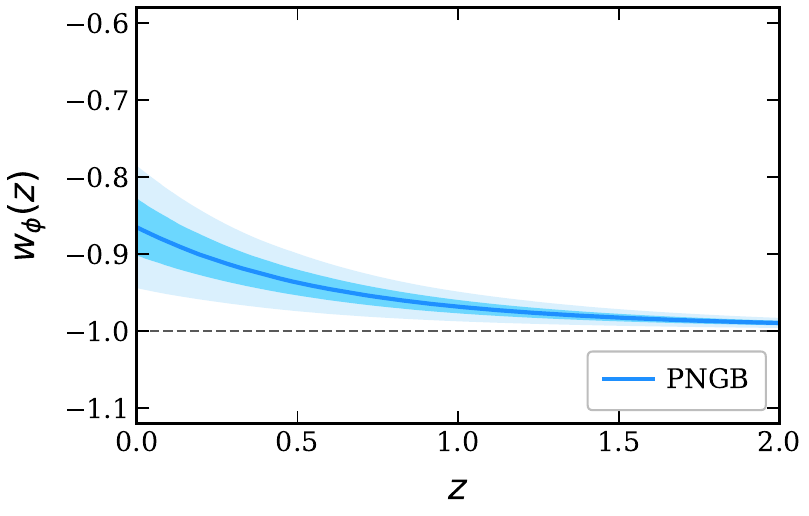}
\caption{PNGB quintessence results.
\emph{Top}: induced likelihood consistency regions in the effective
CPL plane $(w_0^{\rm eff},w_a^{\rm eff})$.
\emph{Bottom}: reconstructed scalar-field equation of state
$w_\phi(z)$. The contours and shaded bands enclose 68\% and 95\% of
the total induced probability $P_Q$.}
	\label{w0wa-pngb}
\end{figure}
%%%%%%%%%%%%%%%%%%%%%%%%%%%%%%%%%%%%%%%%%%%%%%%%%%%%%%%%%%%%%%%%%%
\begin{figure}
	\centering
	\includegraphics[width=7cm]{ 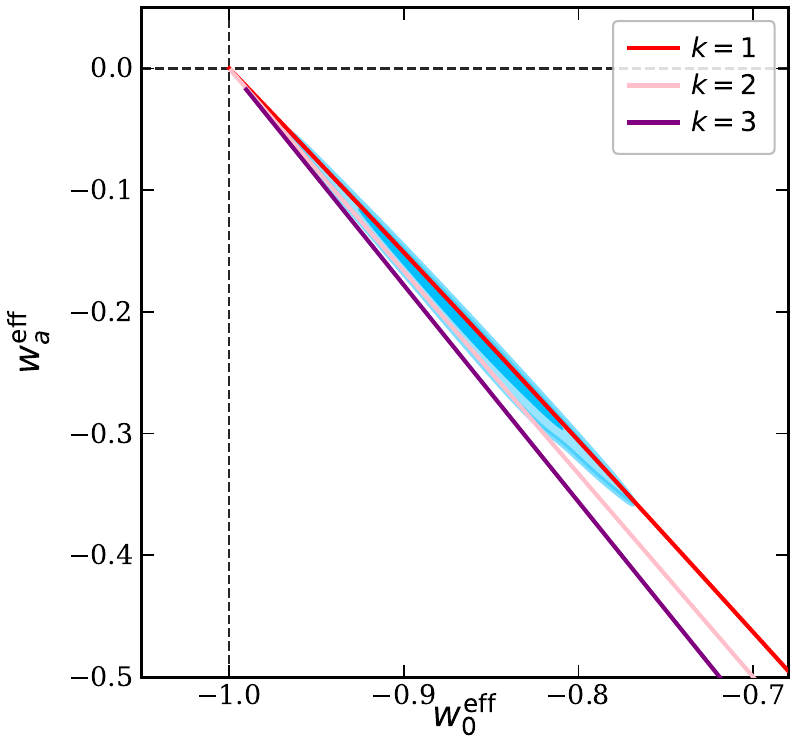}%w0_wa_cos-compare2.pdf
\caption{Comparison in the $(w_0^{\rm eff},w_a^{\rm eff})$ plane for
the PNGB quintessence model. The shaded blue contours show the 68\%
and 95\% induced likelihood consistency regions obtained in this work.
The solid curves show the one-dimensional trajectories of
\citet{Adam:2025kve}, generated by varying the initial field value at
fixed $k$. The two parametrizations are related by
$k=(\sqrt{2}\,f)^{-1}$. The narrow locus reflects the strong
correlations between $(w_0,w_a)$ imposed by PNGB scalar-field dynamics.}\label{w0wa-cos}
\end{figure}
%---------------------------------------------------
The PNGB potential is given by
\begin{equation}
	\tilde V(\tilde\phi) = V_0\,[1+\cos(\tilde\phi/f)],
\end{equation}
where $f$ denotes the axion decay constant, which controls the curvature 
(flatness) of the potential near its maximum.
The overall normalization can be written as $V_0 = m_a^2 f^2$, with $m_a$ the effective mass of the axion-like field.
Due to the underlying symmetry and periodicity, physically distinct initial conditions are restricted to the interval $\tilde\phi_i \in [0,\pi f]$~\citep{Abrahamse:2007te}. Since this range depends on $f$, we sample the misalignment angle $\theta_i\equiv\tilde\phi_i/f$ uniformly%(Table~\ref{tab:models})
, which corresponds to a prior density $\propto1/f$ in the $(\tilde\phi_i,f)$ plane.
%%%%%%%%%%%%%%%%%%%%%%%%%%%%%%%%%%%%%%%%%%%%%%%%%%%%%%%%%%%%%%%%%%
\begin{figure} 
	\centering
	\includegraphics[width=7cm]{ 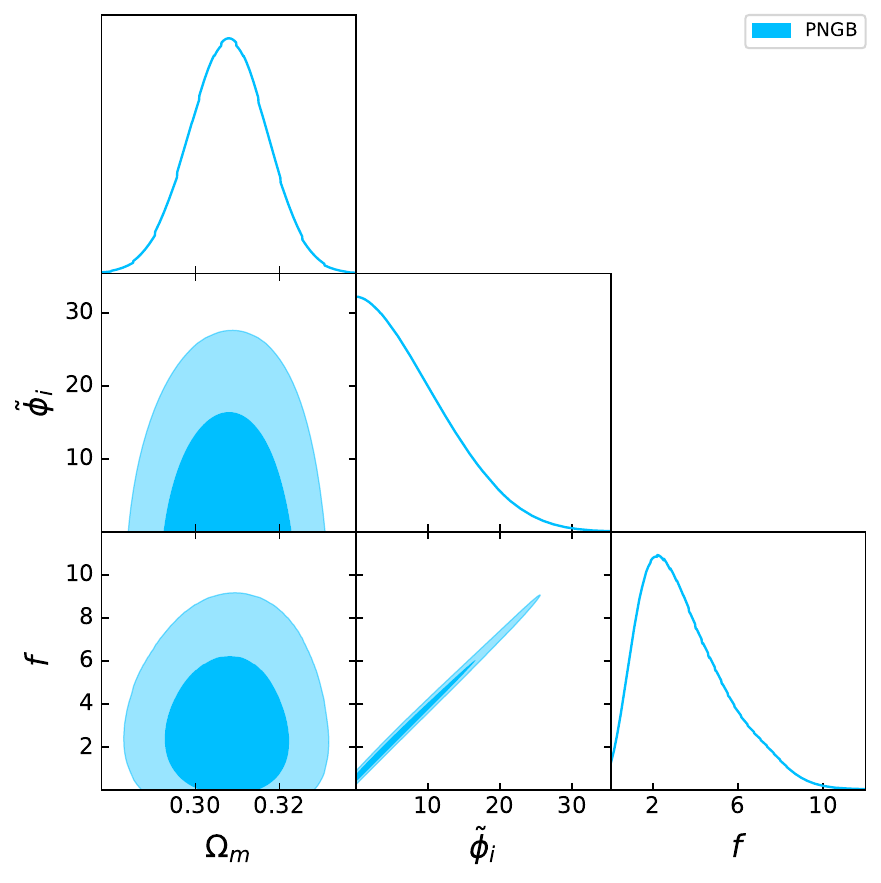}
\caption{Projected 68\% and 95\% induced likelihood
consistency regions for the PNGB quintessence parameters, obtained
from the induced probability $P_Q$.}
\label{omw0wa-pngb}
\end{figure}
%%%%%%%%%%%%%%%%%%%%%%%%%%%%%%%%%%%%%%%%%%%%%%%%%%%%%%%%
We follow the same likelihood-guided mapping procedure described above, sampling $(\Omega_m,\theta_i,f)$ and evolving the scalar-field dynamics to obtain $w_\phi(z)$ and its effective CPL representation. The resulting constraints are presented in Table~\ref{tab:pngb}, with the corresponding $(w_0^{\rm eff}, w_a^{\rm eff})$ contours and $w_\phi(z)$ evolution shown in Figure~\ref{w0wa-pngb}.
As in the exponential case, the allowed region in the
	effective CPL plane -- itself only an approximate, compressed
	representation of the true equation-of-state history $w_\phi(z)$ -- is
confined to a narrow locus characteristic of thawing quintessence, whose shape reflects the restrictions imposed by the underlying scalar-field dynamics.

A useful comparison can be made with the recent analysis of
\cite{Adam:2025kve}, who studied axion-like  quintessence models (cosine potential) using the potential $V(\phi)=\frac{V_0}{2}\left[1+\cos\!\left(\sqrt{2}\,k\,\frac{\phi}{M_p}\right)\right]$.
This form is equivalent to the PNGB potential adopted in the present work under the parameter identification $k = (\sqrt{2}\,f)^{-1}$. 
Their theoretical trajectories in the $(w_0,w_a)$ plane, obtained by varying the initial field value at fixed  $k$, are in good agreement with the region
recovered by our likelihood-guided analysis, as shown in
Figure~\ref{w0wa-cos}. 
%It is worth emphasizing an important methodological distinction. In \citet{Adam:2025kve}, the mapping from model parameters to the $(w_0, w_a)$ plane results in one-dimensional trajectories obtained by varying the initial field value at fixed model parameters. In the present analysis, a likelihood-guided mapping produces a weighted distribution in the $(w_0^{\rm eff}, w_a^{\rm eff})$ plane, reflecting both the theoretical parameter space and external observational constraints. This enables a more complete characterization of the region of phenomenological parameter space consistent with a given quintessence model.\\
It is worth emphasizing an important methodological distinction. In \citet{Adam:2025kve}, the mapping from model parameters to the $(w_0, w_a)$ plane results in one-dimensional trajectories obtained by varying the initial field value at fixed model parameters. In the present analysis, a likelihood-guided mapping produces an induced probability distribution in the $(w_0^{\rm eff}, w_a^{\rm eff})$ plane, reflecting both the theoretical parameter space and external observational constraints. In both cases, the $(w_0,w_a)$ or $(w_0^{\rm eff},w_a^{\rm eff})$ coordinates are used strictly as a phenomenological proxy for comparing scalar-field realizations, not as an independent description of the dark-energy physics itself. This enables a more complete characterization of the region of phenomenological parameter space consistent with a given quintessence model.\\
 %%%%%%%%%%%%%%%%%%%%%%%%%%%%%%%%%%%%%%%%%%%%%%%%%
\begin{table}%[ht]
%\caption{The marginalized mean values of the PNGB potential parameters obtained using the shape-based AP likelihood.}
%\caption{\textcolor{blue}{Marginalized mean values of the PNGB potential
%		parameters obtained using the shape-based AP likelihood.
%		The pair $(w_0^{\rm eff}, w_a^{\rm eff})$ is the two-parameter effective
%		CPL fit used directly in the likelihood-guided mapping
%		(Section~\ref{sec:3}), while $w_{\rm eff}$ (Eq.~\ref{weff-all}) is
%		reported only as an auxiliary, single-number descriptive summary and
%		does not enter the mapping or the resulting parameter constraints.}}
\caption{Induced-probability mean values for the
PNGB quintessence model. The reported intervals enclose
68\% of the corresponding induced probability $P_Q$.}
\label{tab:pngb}
	\centering
	\begin{tabular}{|l|c|}
		\hline
		Parameter & Mean $\pm$68\% interval  \\
		\hline
	{\boldmath$\Omega_m       $} & $0.3077\pm 0.0089          $\\
	\hline
    %< 10.6  
	{\boldmath$\tilde\phi_i         $} & $8.63^{+2.01}_{-8.59}$                  \\
		\hline
	{\boldmath$f              $} & $3.4^{+1.2}_{-2.6}         $\\
		\hline
	{\boldmath$w_0^{\rm eff}            $} & $-0.865\pm 0.038           $\\
		\hline
	{\boldmath$w_a^{\rm eff}            $} & $-0.211^{+0.051}_{-0.062}  $\\
		\hline
	{\boldmath$w_{\phi,0}     $} & $-0.864\pm 0.038           $\\
		\hline
	{\boldmath$w_{\rm eff}          $} & $-0.906\pm 0.026           $\\	\hline
\end{tabular}
\end{table}
%%%%%%%%%%%%%%%%%%%%%%%%%%%%%%%%%%%%%%%%%%%%%%%%%%%%%%%%%%%%%%%%%%
%Figure~\ref{omw0wa-pngb} presents the corresponding $68\%$ and $95\%$ likelihood-guided constraints on the  PNGB parameters.
%The inferred values of the decay constant $f$ favor a sufficiently flat potential to sustain late-time cosmic acceleration.
%Consistently, the reconstructed equation-of-state history remains above the phantom divide and shows no crossing of $w=-1$ within the observationally probed redshift range.
Figure~\ref{omw0wa-pngb} presents the corresponding $68\%$ and $95\%$ likelihood-guided constraints on the  PNGB parameters.
The inferred values of the decay constant $f$ favor a sufficiently flat potential to sustain late-time cosmic acceleration.
Consistently, the numerically reconstructed physical
equation-of-state history $w_\phi(z)$ (Figure~\ref{w0wa-pngb}, bottom panel)
remains above the phantom divide and shows no crossing of $w=-1$ within the observationally probed redshift range, confirming that this behavior is a genuine feature of the underlying scalar-field solution and not an artifact of the effective CPL fit.

As discussed by~\citet{Scherrer:2007pu}, the slow-roll conditions for PNGB
models are satisfied for all present-day field values provided that
$f > 1$. Our inferred mean decay constant $f = 3.4^{+1.2}_{-2.6}$ lies
above this threshold, but the lower edge of the quoted 68\%
induced-probability interval extends below $f = 1$; consequently, our
mapping is broadly consistent with, but does not statistically confirm,
the $f > 1$ regime favored by previous PNGB quintessence studies,
although the exact numerical bound is known to depend on the adopted parameterization and priors. The comparison for the initial field value is less direct: earlier analyses often preferred configurations with the field starting near the top of the potential, whereas in our case the marginalized mean of $\tilde{\phi}_i$ is strongly affected by the bounded prior $\tilde{\phi}_i \in [0, \pi f]$ and by its degeneracy with $f$. For this reason, the physically more meaningful comparison is in terms of the misalignment angle $\tilde{\phi}_i / f$ or the full two-dimensional induced distribution in $(\tilde{\phi}_i, f)$,  rather than the one-dimensional mean of $\tilde{\phi}_i$ alone.

Overall, our results are in good agreement with previous theoretical and
phenomenological studies of PNGB dark energy and further demonstrate the
ability of the likelihood-guided mapping framework to connect late-time
geometric constraints with symmetry-protected quintessence models
\citep{Abrahamse:2007te,Kamionkowski:2014zda,Marsh:2015xka,Smer-Barreto:2015pla}.
%----------------------------------------------------------IPL
\subsection{Inverse power-law (Ratra--Peebles) potential}
\label{sec:ipl}
%----------------------------------------------------------
A widely studied and theoretically well-motivated class of quintessence models
is based on the inverse power-law (IPL) potential, originally proposed by
Ratra and Peebles as a dynamical alternative to a cosmological constant \cite{Ratra:1987rm},
\begin{equation}
  \tilde V(\tilde\phi) = V_0\,\tilde\phi^{-n}.
\end{equation}
The exponent $n$ controls the steepness of the potential and hence the evolution
of the scalar field and dark energy density, with the limit $n\to 0$ continuously recovering a constant potential and the $\Lambda$CDM model.
%Physically viable IPL models are conventionally restricted to non-negative values, $n\ge0$.

For $n>0$, the potential is monotonically decreasing, ensuring the existence of
a stable tracker (attractor) solution during the radiation- and matter-dominated epochs \citep{Ratra:1987rm,Liddle:1998xm,Steinhardt:1999nw,Copeland:2006wr}.
Along this tracker, the scalar-field energy density remains subdominant at early times, preserving the standard thermal history of the Universe, and becomes
cosmologically relevant only at late times, naturally driving accelerated expansion without severe fine-tuning of initial conditions.

%Unlike the exponential and PNGB potentials discussed above—which realize thawing dynamics for the slow-roll initial conditions adopted in this work—the IPL modelis intrinsically a freezing quintessence scenario. The scalar field rolls more rapidly in the past and gradually slows down as dark energy begins to dominate, with the equation-of-state parameter $w_\phi$ evolving toward $-1$ at late times. 
In the matter-era tracker, $w_\phi$ satisfies the well-known approximate relation
\begin{equation}
  w_\phi \simeq \frac{n\,w_m - 2}{n+2},
\end{equation}
which for matter domination ($w_m=0$) yields
$w_\phi\simeq -2/(n+2)$, implying $w_\phi>-1$ and a smooth approach to
$w_\phi=-1$ as $n\to0$ \citep{Ratra:1992ut}.
For $n < 0$, the potential becomes a positive power of $\phi$ and no
longer belongs to the conventional inverse-power-law Ratra--Peebles
tracker class considered here. We therefore restrict the present
analysis to $n \geq 0$ \citep{Ratra:1987rm,Copeland:2006wr,Park:2025fbln}.\\
%%%%%%%%%%%%%%%%%%%%%%%%%%%%%%%%%%%%%%%%%%%%%%%%%%%%%%%%%%%%%%%%%
\begin{figure} 
	\centering
	\includegraphics[width=7cm]{ 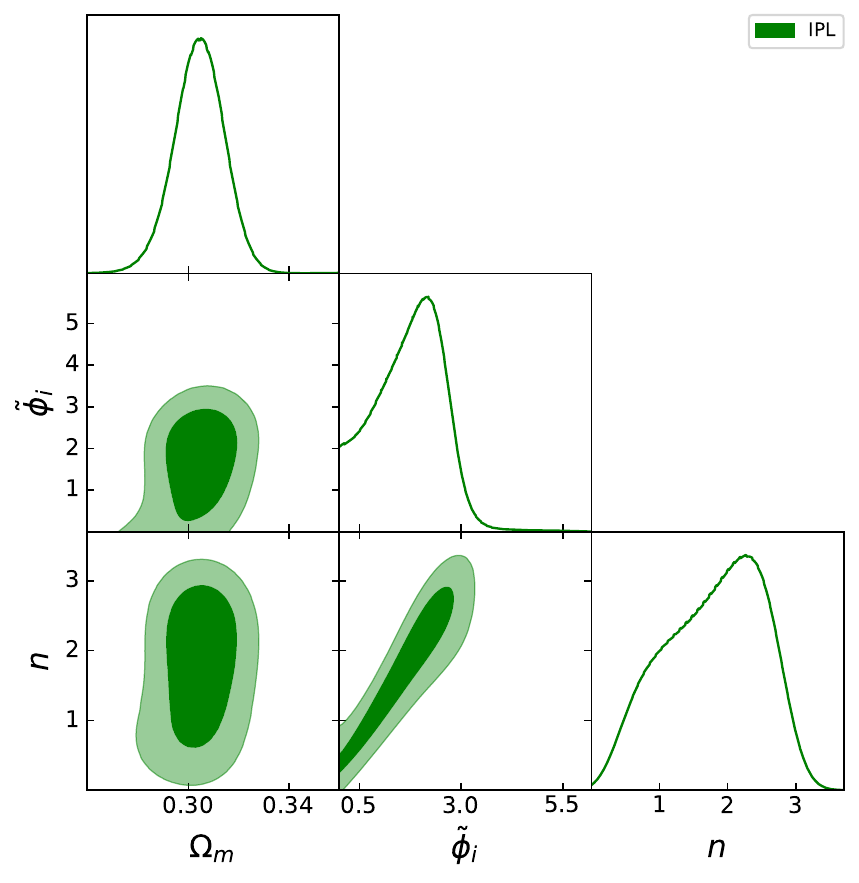}
\caption{Projected 68\% and 95\% induced likelihood
consistency regions for the IPL quintessence parameters, obtained
from the induced probability $P_Q$.}
\label{omw0wa-ipl}
\end{figure}
%%%%%%%%%%%%%%%%%%%%%%%%%%%%%%%%%%%%%%%%%%%%%%%%%%%%%%%%%%%%%%%%%%%
%%%%%%%%%%%%%%%%%%%%%%%%%%%%%%%%%%%%%%%%%%%%%%%%%%%%%%%%%%%%%%%%%%
\begin{figure} 
	\centering
    \includegraphics[width=7cm,height=4cm]{ 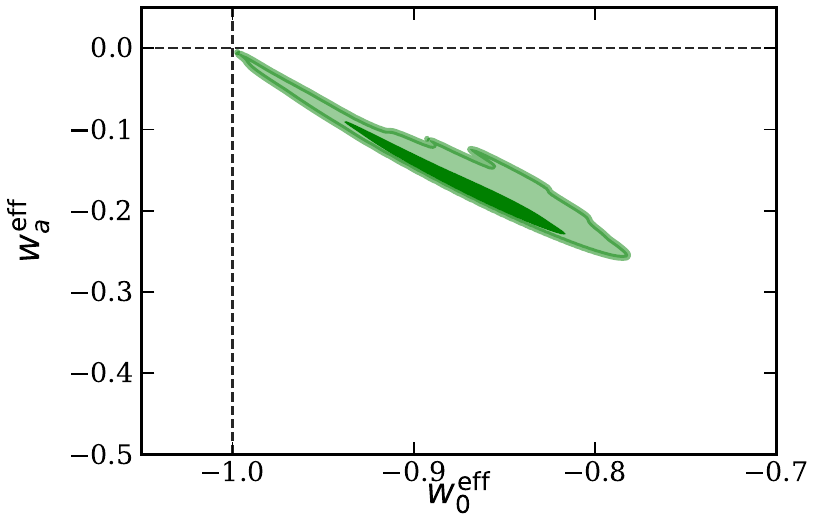}
	\includegraphics[width=7cm,height=4cm]{ 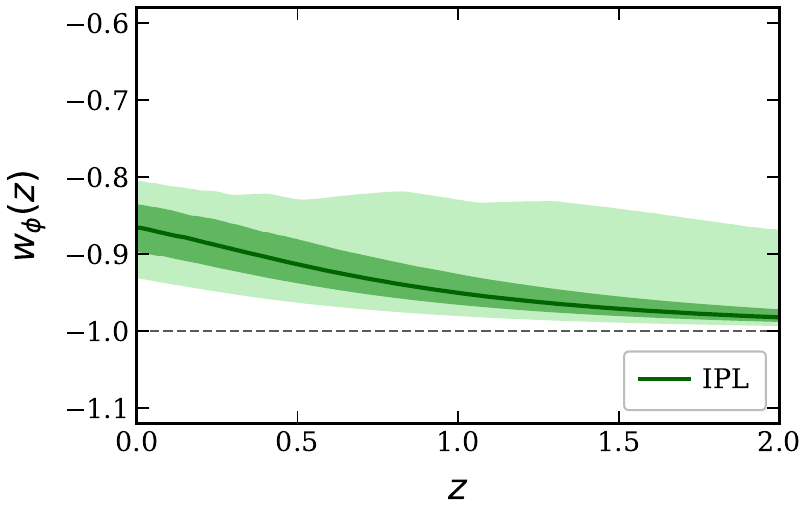}
\caption{IPL quintessence results.
\emph{Top}: induced likelihood consistency regions in the effective
CPL plane $(w_0^{\rm eff},w_a^{\rm eff})$.
\emph{Bottom}: reconstructed scalar-field equation of state
$w_\phi(z)$. The contours and shaded bands enclose 68\% and 95\% of
the total induced probability $P_Q$.}
	\label{w0wa-ipl}
\end{figure}
%%%%%%%%%%%%%%%%%%%%%%%%%%%%%%%%%%%%%%%%%%%%%%%%%%%%%%%%%%%%%%%%%%%
Applying the likelihood-guided mapping procedure, we obtain the
constraints summarized in Table~\ref{tab:ipl} and
Figure~\ref{omw0wa-ipl}. Our inferred value $n = 1.84^{+0.82}_{-0.67}$
is larger than values typically favored in several previous analyses.
For example, \cite{Farooq:2013dra}  performed a joint analysis of $H(z)$, SNIa, and BAO
data in a non-flat geometry within the IPL framework, obtaining a
best-fit value around $n \approx 0.46$, with relatively broad
constraints. The quantitative difference should not be interpreted as a
direct tension, since the analyses employ different datasets,
geometries, priors, and statistical procedures.
In particular, \cite{Park:2025fbln} showed that low-redshift probes favor small,
positive values of $n$, while CMB-inclusive analyses remain consistent with
$\Lambda$CDM. 
% Figure \ref{w0wa-ipl}
%shows that although the IPL potential is intrinsically a tracker model, its effective CPL
%representation over the limited redshift range probed by the tomographic AP data
%can occupy a narrow region in the $(w_0,w_a)$ plane that partially overlaps with
%thawing-like phenomenology. This behavior reflects the CPL compression of a mildly
%curved $w_\phi(z)$ history over a finite redshift interval, rather than a change
%in the underlying physical dynamics.
%Figure \ref{w0wa-ipl} shows that although the IPL potential is intrinsically a tracker model, its effective CPL representation -- an approximate, compressed proxy for the true $w_\phi(z)$ history, not a restatement of it -- \textcolor{magenta}{over the fit window $0<z\le z_{\rm fit}$} can occupy a narrow region in the $(w_0,w_a)$ plane that partially overlaps with thawing-like phenomenology. This behavior reflects the CPL compression of a mildly curved $w_\phi(z)$ history over a finite redshift interval, rather than a change in the underlying physical dynamics.
Although the IPL potential admits tracker solutions, the scalar-field histories obtained with our adopted initial conditions exhibit thawing-like evolution over the redshift interval shown in Figure~\ref{w0wa-ipl}, with $w_\phi(z)$ approaching $-1$ toward higher redshifts. Their effective-CPL representations occupy a narrow region in the $(w_0^{\rm eff},w_a^{\rm eff})$ plane that overlaps with thawing-like phenomenology. This behavior reflects the evolution of the numerical scalar-field solutions and their compression into an approximate CPL description over the finite fitting interval, rather than demonstrating that the solutions follow the conventional IPL tracker.
%%%%%%%%%%%%%%%%%%%%%%%%%%%%%%%%%%%%%%
\begin{table}%[ht]
%\caption{The marginalized mean values of IPL potential parameters obtained using the shape-based AP likelihood.}
%\caption{\textcolor{blue}{Marginalized mean values of the IPL potential
%		parameters obtained using the shape-based AP likelihood.
%		The pair $(w_0^{\rm eff}, w_a^{\rm eff})$ is the two-parameter effective
%		CPL fit used directly in the likelihood-guided mapping
%		(Section~\ref{sec:3}), while $w_{\rm eff}$ (Eq.~\ref{weff-all}) is
%		reported only as an auxiliary, single-number descriptive summary and
%		does not enter the mapping or the resulting parameter constraints.}}
\caption{Induced-probability mean values for the
IPL quintessence model. The reported intervals enclose
68\% of the corresponding induced probability $P_Q$.}
	\centering
	\begin{tabular}{|l|c|}
		\hline
		Parameter & Mean $\pm$68\% interval  \\
		\hline
{\boldmath$\Omega_m       $} & $0.3043\pm 0.0095          $\\
\hline
{\boldmath$\tilde\phi_i         $} & $1.74^{+0.90}_{-0.69}      $\\
\hline
{\boldmath$n              $} & $1.84^{+0.82}_{-0.67}         $\\
\hline
{\boldmath$w_0^{\rm eff}  $} & $-0.859\pm 0.034           $\\
\hline
{\boldmath$w_a^{\rm eff}  $} & $-0.160^{+0.024}_{-0.052}  $\\
\hline
{\boldmath$w_{\phi,0}     $} & $-0.866\pm 0.032           $\\
\hline
{\boldmath$w_{\rm eff}        $} & $-0.889^{+0.022}_{-0.038}  $\\\hline
\end{tabular}
\label{tab:ipl}
\end{table}
%-----------------------------
\section{Summary and Discussion}\label{sub:dis}%: Effective Dark 
\begin{figure*}
\centering
\leftline{\textbf{(a)}}
\includegraphics[width=0.95\textwidth]{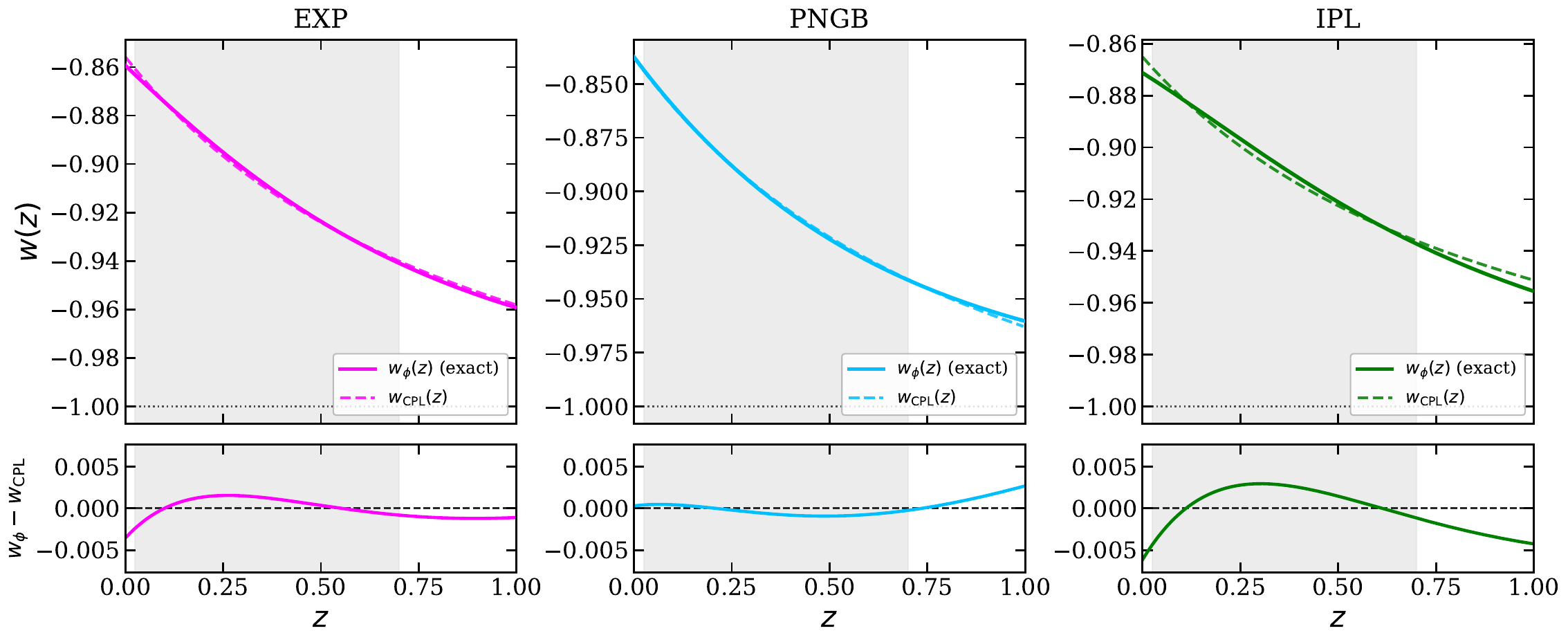}\\[4pt]
\leftline{\textbf{(b)}}
\includegraphics[width=0.95\textwidth]{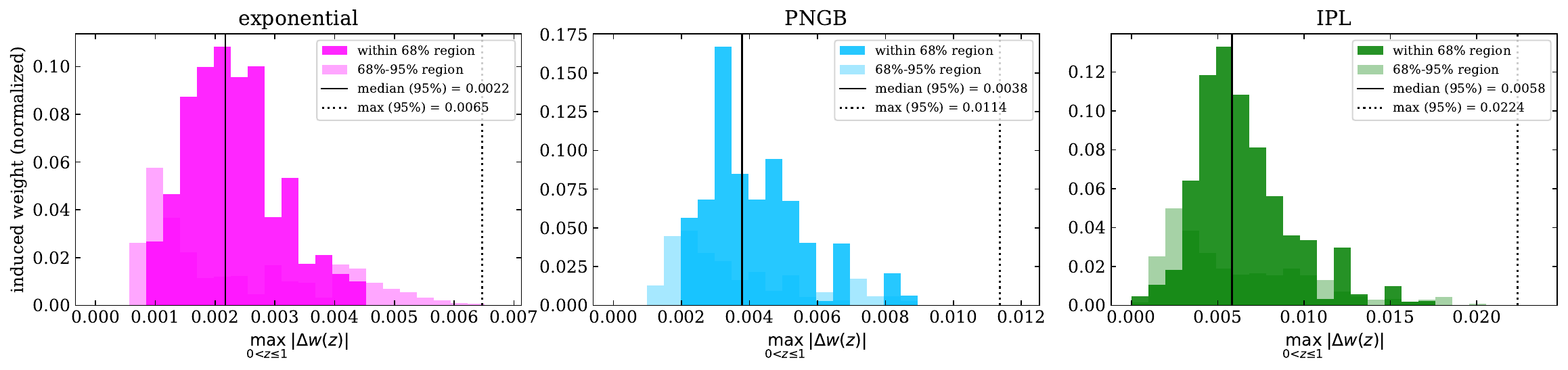}
\caption{
Validation of the effective-CPL compression.
The effective CPL parameters are obtained by fitting
the scalar-field equation of state over
$0<z\leq z_{\rm fit}=1$ [Eq.~\ref{eq:cpl-fit}].
(a) Exact scalar-field histories $w_\phi(z)$
(solid curves) and their effective-CPL approximations
$w_{\rm CPL}(z)=w_0^{\rm eff}+w_a^{\rm eff}(1-a)$
(dashed curves) for the exponential, PNGB,
and IPL models, evaluated at the
induced-probability mean parameter values
reported in Tables~\ref{tab:exp}--\ref{tab:ipl}.
The lower panels show the corresponding residuals,
$\Delta w(z)=w_\phi(z)-w_{\rm CPL}(z)$,
over the fit window $0<z\leq1$; the gray band marks the tomographic AP range ($0.025\leq z\leq0.7$).
(b) Induced-probability-weighted distributions
of the maximum absolute residual,
$\Delta w_{\max}=\max_{0<z\leq1}|\Delta w(z)|$,
for realizations within the 68\% and 95\%
highest-induced-probability regions of each model.
Dark histograms represent the 68\% region,
while lighter histograms show the additional
realizations between the 68\% and 95\% regions.
Solid and dotted vertical lines indicate
the weighted median and maximum residual,
respectively, within the 95\% region.
}
\label{fig:wz-comparison}
\end{figure*}

\begin{figure*}
\centering
\includegraphics[width=0.98\textwidth]{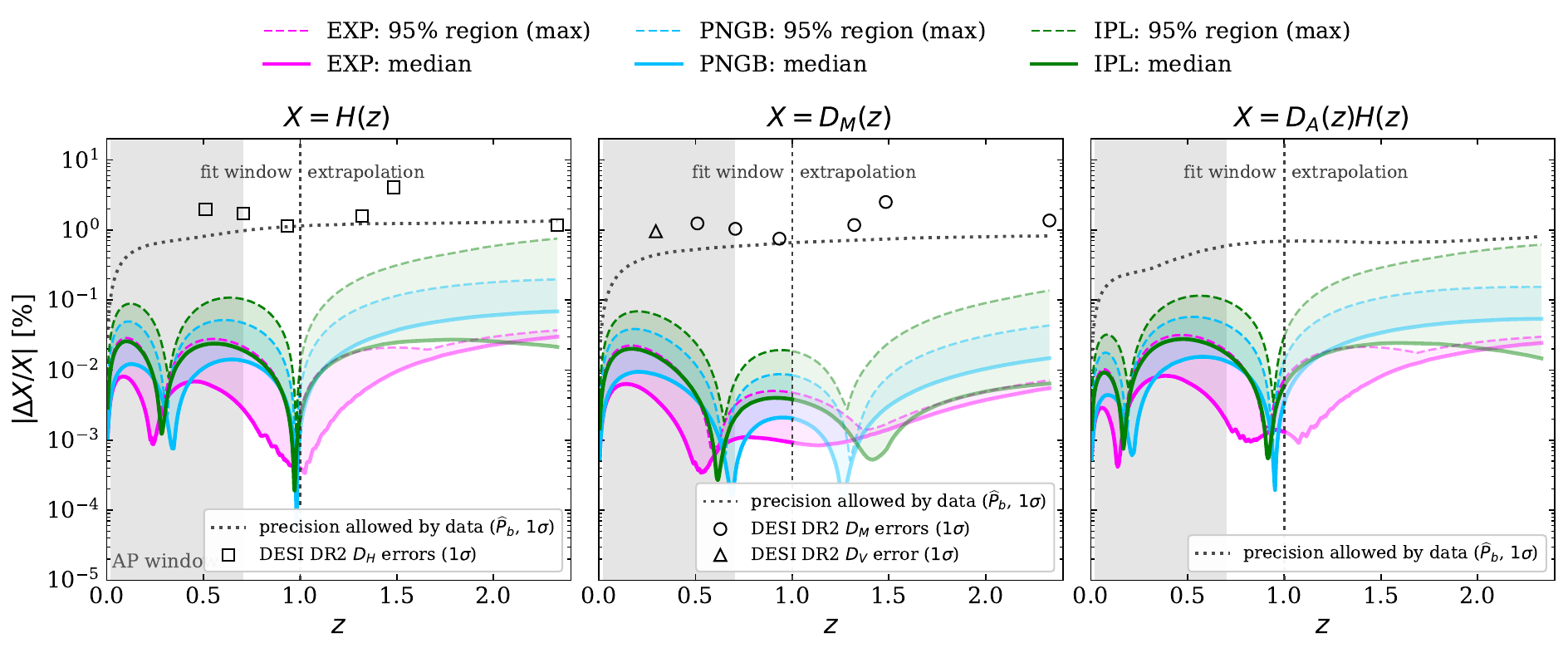}
\caption{Fractional differences between the exact scalar-field predictions and
their effective-CPL counterparts for $H(z)$ (left), $D_M(z)$ (middle), and
$D_A(z)H(z)$ (right), over all realizations in the 95\% region of each model
(the same set as in Table~\ref{tab:validation}). Solid and dashed lines give
the $P_Q$-weighted median and the maximum at each redshift; the shading spans
the range between them. Dotted curves show the fractional $1\sigma$
posterior-predictive spread from $\widehat{P}_b$ within the CPL family; they
vanish as $z\to0$ because $E(0)=1$ and $D_M\to z$ (in units of $c/H_0$) by
construction. Open squares, circles, and triangles mark the fractional
$1\sigma$ errors of the DESI DR2 $D_H/r_d$, $D_M/r_d$, and $D_V/r_d$ (BGS)
measurements; $D_AH$ is not measured directly by BAO, so the right panel has
no data points. The gray band marks the AP window, and the vertical dotted
line marks $z_{\rm fit}=1$, beyond which the CPL predictions are
extrapolations. Even the maximum residuals (dashed curves) lie below the
dotted curves and the DESI DR2 uncertainties marked by the open symbols,
indicating that, at each redshift, the mapping errors are small relative to
both the predictive spread implied by $\widehat P_b$ and the individual DESI
DR2 measurement uncertainties. The covariance-weighted comparison is
quantified by $\chi^2_{\rm dist}$ (Table~\ref{tab:validation}).}
\label{fig:obs-validation} 
\end{figure*}

%----------------------------------------------------
%-----------------------------------------------------
In this work, we have derived induced likelihood-guided constraints on three physically motivated quintessence dark-energy models
%In this work, we have constrained three physically motivated quintessence dark energy models
--exponential, pseudo--Nambu--Goldstone boson (PNGB),
and inverse power-law (IPL)---using a likelihood-guided mapping framework that exploits late-time geometric observables.
Rather than performing a separate Markov Chain Monte Carlo analysis for each
specific potential, we adopted the Chevallier--Polarski--Linder (CPL)
parameter space as a phenomenological intermediate layer.
For each scalar-field realization, we explicitly solved the background
dynamics and compressed the resulting equation-of-state history into effective
CPL parameters, $(w_0^{\rm eff}, w_a^{\rm eff})$, over $0<z\le z_{\rm fit}=1$, which contains the AP range and most of
the supernova and low-redshift BAO data entering $P_b$. Over the 95\% regions,
the residuals of the mapped CPL models in $H(z)$ and $D_M(z)$ up to $z=2.33$
remain below the corresponding DESI DR2 BAO uncertainties, their
covariance-weighted separations from the exact predictions are
$\chi^2_{\rm dist}\le0.54$ for DESI DR2 BAO and $\le0.013$ for Pantheon+, and
the $D_AH$ residuals in the AP window are at most $0.27$ of the
posterior-predictive spread implied by $\widehat P_b$, which serves only as a
reference scale and not as the AP measurement uncertainty. Alternative
mapping prescriptions shift the inferred parameter means by at most $0.05$ of
their 68\% half-widths
(Figs.~\ref{fig:wz-comparison} and \ref{fig:obs-validation},
Table~\ref{tab:validation}).
An induced probability was then assigned by evaluating the external CPL
	probability distribution from \citet{Dong:2025ukl} at these effective
	parameters, yielding induced probability distributions over the
	underlying quintessence parameter space.
 
%The key observational input is the externally derived three-dimensional CPL probability distribution $P_b(\Omega_m, w_0, w_a)$ derived from the tomographic AP test combined with DESI BAO and Pantheon+ supernova data \citep{Dong:2025ukl}, summarized in Section~\ref{sec:2}. \textcolor{red}{The external distribution favors $w>-1$ at low redshift, while its marginalized $w_a$ is consistent with zero; a joint preference for $w_0w_a$CDM over $\Lambda$CDM does not by itself imply a significant detection of $w_a\neq0$.}
The key observational input is the externally derived 
three-dimensional CPL probability distribution
$P_b(\Omega_m, w_0, w_a)$ derived from the tomographic AP 
test combined with DESI BAO and Pantheon+ supernova data 
\citep{Dong:2025ukl}, summarized in Section~\ref{sec:2}. 
This distribution favors an equation of state with $w>-1$ 
at low redshifts, while allowing for weak time evolution, 
with the marginalized constraint on $w_a$ remaining 
consistent with zero.
Our framework translates this phenomenological preference 
into model-specific constraints on the fundamental 
scalar-field parameters.

%%%%%%%%%%%%%%%%%%%%%%%%%%%%%%%%%%%%%%%%%%%%%
For \textbf{the exponential potential} $V(\tilde\phi) = V_0 e^{-\lambda\tilde\phi}$,
the likelihood-guided mapping yields
$\lambda = 0.96^{+0.11}_{-0.10}$, a constraint that lies comfortably
within the physically required range $0 < \lambda < \sqrt{2}$ for
late-time cosmic acceleration.
The inferred matter density $\Omega_m = 0.306 \pm 0.009$ is fully
consistent with other independent constraints.
%The allowed region in the effective CPL plane is confined to a narrow, elongated locus occupying only a restricted subset of the raw CPL posterior, reflecting the strong theoretical priors imposed by canonical scalar-field dynamics.
The allowed region in the effective CPL plane is confined to a narrow,
elongated locus occupying only a restricted subset of the external CPL
distribution. The shape of this locus reflects the
restrictions imposed by canonical scalar-field dynamics, while its extent
along the locus is determined by the observational weighting and the adopted
priors on the potential parameters.
Our constraint on $\lambda$ is consistent with recent observational
studies; for example, \citet{Akrami:2025zlb} reported
$\lambda = 0.698 \pm 0.187$ for a flat universe and
$\lambda = 0.722 \pm 0.195$ when spatial curvature is allowed,
while \citet{Alestas:2025syk} found comparable effective slopes in a
double-exponential two-field scenario.
The agreement across independent datasets and methodologies provides a
useful consistency check on the likelihood-guided mapping as a tool for
connecting late-time geometric data with physically motivated
scalar-field dynamics.
 
%%%%%%%%%%%%%%%%%%%%%%%%%%%%%%%%%%%%%%%%%%%%%%%%%%%%%%%%%%%%%%%%%%%%
For \textbf{the PNGB potential} $V(\tilde\phi) = V_0[1+\cos(\tilde\phi/f)]$,
the framework yields an axion decay constant $f = 3.4^{+1.2}_{-2.6}$,
whose mean favors a sufficiently flat potential to sustain late-time
cosmic acceleration. Thus, the result is broadly compatible with the
regime in which the PNGB potential satisfies the slow-roll conditions
over a wide range of field values, but should not be interpreted as a
lower bound $f > 1$  \citep{Scherrer:2007pu}.
The inferred matter density is $\Omega_m = 0.308 \pm 0.009$, consistent
with the exponential case.
The allowed region in the effective CPL plane -- again,
	an approximate representation of the underlying field dynamics rather
	than an equivalent physical description -- is
similarly confined to a narrow locus, which is in good agreement with the one-dimensional trajectories predicted by \citet{Adam:2025kve} for cosine quintessence.
The inferred decay constant favors a sufficiently flat potential to sustain
late-time acceleration while remaining consistent with symmetry-based
expectations from axion physics
\citep{Abrahamse:2007te,Kamionkowski:2014zda,Marsh:2015xka,
Smer-Barreto:2015pla}.
An important methodological advantage of our approach over trajectory-based
mappings is that it produces a weighted two-dimensional distribution in the
$(w_0^{\rm eff}, w_a^{\rm eff})$ plane, reflecting both the theoretical
parameter space and external observational constraints simultaneously,
rather than one-dimensional curves obtained by varying a single parameter.

%%%%%%%%%%%%%%%%%%%%%%%%%%%%%%%%%%%%%%%%%%%%%
% FIGURE A -- w_phi(z) vs w_CPL(z), representative realization per model
%%%%%%%%%%%%%%%%%%%%%%%%%%%%%%%%%%%%%%%%%%%%%
%%%%%%%%%%%%%%%%%%%%%%%%%%%%%%
For \textbf{the inverse power-law} (IPL, Ratra--Peebles) potential
$V(\tilde\phi) = V_0\tilde\phi^{-n}$, the mapping yields
$n = 1.84^{+0.82}_{-0.67}$, indicating a preference for moderate dynamical
evolution.
The matter density is $\Omega_m = 0.304\pm0.010$. Our inferred value
$n = 1.84^{+0.82}_{-0.67}$ is larger than the value $n \approx 0.46$
reported by \citet{Farooq:2013dra} from a joint $H(z)$, SNIa, and BAO
analysis in non-flat geometry. This quantitative difference should not
be interpreted as a direct tension, since the two analyses employ
different datasets, geometries, priors, and statistical procedures, and
a rigorous comparison would require evaluating both under matched
assumptions.
The result is also in qualitative agreement with \citet{Park:2025fbln},
who showed that low-redshift probes favor small positive values of $n$
while CMB-inclusive analyses remain consistent with $\Lambda$CDM.
%Although the IPL model is intrinsically a tracker (freezing) quintessencenscenario, its effective CPL representation \textcolor{magenta}{over the fit window $0<z\le z_{\rm fit}$} maps onto a narrow region that partially overlaps with thawing-like phenomenology, illustrating the inherent degeneracy of the CPL description when applied to models with qualitatively distinct dynamical regimes.\\
Although the IPL potential admits tracker solutions, the scalar-field histories obtained with our adopted initial conditions exhibit thawing-like evolution over the redshift range considered. Their effective-CPL representations occupy a narrow region overlapping with thawing-like phenomenology, reflecting the behavior of the numerical solutions rather than necessarily indicating conventional tracker dynamics. The constraint on $n$ therefore applies to this thawing-like
branch, set by our initial conditions, rather than to tracker-initialized IPL
solutions.
The comparisons with existing direct analyses should be
	regarded as consistency checks rather than matched validations, since
	the studies employ different datasets, priors, parameter conventions,
	geometrical assumptions, and redshift ranges. A controlled comparison
	would require applying both approaches to identical data and priors,
	including reconstruction of the simulation-calibrated tomographic AP
	likelihood for arbitrary scalar-field cosmologies
	(Section~\ref{sec2-4}), which is not possible from the publicly
	released CPL probability distribution alone. We therefore leave such
	a direct comparison for future work.\\
The mapping also offers a structural computational
	advantage. Once the external CPL distribution
	$P_b(\Omega_m,w_0,w_a)$ is interpolated, each quintessence realization
	requires only integration of the background scalar-field equations
	(Equations~\ref{eq:Ea}--\ref{eq:KG_a}), compression to effective CPL
	parameters, and evaluation of the interpolated probability. A direct
	analysis using the same tomographic AP information would additionally
	require the underlying clustering likelihood and its simulation-based
	calibration for scalar-field cosmologies, since this calibration was
	performed once, externally, by \citet{Dong:2023jtk,Dong:2025ukl}.
	Since no matched direct pipeline is currently available, we do not
	assign a quantitative speed-up factor to this advantage.\\
%%%%%%%%%%%%%%%%%%%%%%%%%%%%%%%%%%%%%%%%

Compressing $w_\phi(z)$ into $(w_0^{\rm eff},w_a^{\rm eff})$ necessarily
discards features not captured by the linear CPL form, such as
higher-order curvature or localized and non-monotonic evolution.
Moreover, agreement at the background level does not imply equivalent
perturbation or structure-growth histories. The following consistency
check therefore tests only the accuracy of the CPL representation of
$w_\phi(z)$ and not its equivalence for growth-sensitive observables.\\	
We assess the effective-CPL compression first in the space in which the mapping is defined, i.e.\ by comparing the exact scalar-field history $w_\phi(z)$ with its reconstruction
\begin{equation}
	w_{\rm CPL}(z)\equiv w_0^{\rm eff}
	+w_a^{\rm eff}\!\left(1-\frac{1}{1+z}\right),
	\label{eq:wcpl_recon}
\end{equation}
through the residual
\begin{equation}
	\Delta w(z)\equiv w_\phi(z)-w_{\rm CPL}(z).
	\label{eq:w_residual}
\end{equation}
%%%%%%%%%%%%%%%%%%%%%%%
\begin{table*}
\caption{Accuracy of the CPL mapping for all grid realizations inside the 95\%
induced-probability region of each model.
Column~2: maximum $|\Delta w|$ over the fit window $0<z\le 1$.
Columns~3--6: maximum fractional difference between the exact and mapped
predictions, over the AP window ($0.025\le z\le 0.7$) or up to $z=2.33$;
these are the maxima of the dashed curves in Fig.~\ref{fig:obs-validation}.
Columns~7--8: maximum covariance-weighted separation $\chi^2_{\rm dist}$
between the exact and mapped predictions for DESI DR2 BAO and Pantheon+
[Eqs.~(\ref{eq:chi2dist_bao})--(\ref{eq:chi2dist_sn})]; this is not the
data-$\chi^2$ difference used in test~(iv).
Column~9: largest shift of any parameter mean among the four alternative
mappings, in units of its 68\% half-width.}
\label{tab:validation}
\centering
\begin{tabular}{lcccccccc}
\hline\hline
Model & $|\Delta w|_{z\le1}$ & $|\Delta H/H|_{\rm AP}$ & $|\Delta(D_AH)/(D_AH)|_{\rm AP}$ & $|\Delta H/H|_{z\le2.33}$ & $|\Delta D_M/D_M|_{z\le2.33}$ & $\chi^2_{\rm dist,BAO}$ & $\chi^2_{\rm dist,SN}$ & max shift \\
\hline
Exponential & $0.0065$ & $0.029\%$ & $0.032\%$ & $0.037\%$ & $0.022\%$ & $0.001$ & $0.001$ & $0.02\sigma$ \\
PNGB        & $0.0114$ & $0.052\%$ & $0.057\%$ & $0.20\%$  & $0.043\%$ & $0.04$  & $0.004$ & $0.05\sigma$ \\
IPL         & $0.0224$ & $0.11\%$  & $0.12\%$  & $0.75\%$  & $0.14\%$  & $0.54$  & $0.013$ & $0.04\sigma$ \\
\hline\hline
\end{tabular}
\end{table*}

%%%%%%%%%%%%%%%%%%%%%%%%%%%%%%%%%%%%%%%%%%%%%
% FIGURE B -- distribution of max|Delta w(z)| over the 68%/95%
% induced-weight region (validation across the region, not one point)
%%%%%%%%%%%%%%%%%%%%%%%%%%%%%%%%%%%%%%%%%%%%%

At the mean parameters of Tables~\ref{tab:exp}--\ref{tab:ipl}
[Fig.~\ref{fig:wz-comparison}(a)], $|\Delta w|$ is at most about $0.004$, $0.003$,
and $0.007$ over the fit window for the exponential, PNGB, and IPL models. To
test the full supported region, we computed
$\Delta w_{\max}\equiv\max_{0<z\le1}|\Delta w(z)|$ for every realization in the
68\% and 95\% highest-weight regions, obtained by ranking the grid realizations
by $P_Q$ [Fig.~\ref{fig:wz-comparison}(b)]. Within the 95\% regions its
$P_Q$-weighted median is $0.0022$, $0.0038$, and $0.0058$, and its maximum
$0.0065$, $0.0114$, and $0.0224$.

%\textcolor{magenta}{Because $\widehat P_b$ was derived from distance measurements, we also translate these residuals into the observables that enter it: $H(z)$, the comoving distance $D_M(z)$, and the AP combination $D_A(z)H(z)$, computed for the exact solution and for its effective CPL model with the same $\Omega_m$, for all realizations in the 95\% regions (Table~\ref{tab:validation}). Two reference scales are used: the $1\sigma$ precision with which $\widehat P_b$ itself constrains each observable within the CPL family ($0.13$--$0.97\%$ for $H$ and $0.07$--$0.59\%$ for $D_AH$ across the AP window), and the DESI DR2 BAO uncertainties ($0.75$--$4\%$). Within the AP window, the residuals are at most $0.03\%$, $0.06\%$, and $0.12\%$ for the exponential, PNGB, and IPL models, respectively, well below the precision of $\widehat P_b$ at the same redshift (Fig.~\ref{fig:obs-validation}).}

Since $\widehat P_b$ is constrained by background distances, we also compare
$H$, $D_M$, and $D_AH$ of each exact solution in the 95\% region with those of
its CPL counterpart at the same $\Omega_m$, through
$|\Delta X/X|=|X_{\rm exact}/X_{\rm CPL}-1|$ (Fig.~\ref{fig:obs-validation},
Table~\ref{tab:validation}). Two reference scales are used: the $1\sigma$
posterior-predictive spread of each quantity implied by $\widehat P_b$ within
the CPL family, and the DESI DR2 errors. In the AP window the largest $D_AH$
residuals are $0.032\%$, $0.057\%$, and $0.12\%$, at most $0.10$, $0.16$, and
$0.27$ of the posterior-predictive spread at the same redshift and well below
the DESI errors ($\approx0.75$--$4\%$). This spread serves only as a reference
scale; it is not the measurement error of the AP statistic, whose
simulation-calibrated likelihood cannot be re-evaluated for scalar-field models
from the released data. Beyond $z_{\rm fit}$, where the CPL form is
extrapolated, the residuals up to the highest DESI redshift, $z_{\rm eff}=2.33$,
reach $0.037\%$, $0.20\%$, and $0.75\%$ in $H$ and $0.022\%$, $0.043\%$, and
$0.14\%$ in $D_M$; the largest value arises only for a few IPL realizations at
the edge of the 95\% region and remains below the corresponding DESI $D_H$
error.

Pointwise residuals ignore correlations and nuisance parameters and do not
cover the supernovae. We therefore also measure the separation of the two
predictions in the metric of the data covariance. For BAO, let
$\mathbf t$ be the vector of the DESI DR2 observables ($D_M$ and $D_H$, or
$D_V$, at each effective redshift) predicted in units of $c/H_0$, so that the
model prediction for the measured ratios $D/r_d$ is $s\,\mathbf t$ with
$s\equiv c/(H_0r_d)$. For a CPL model with parameters $(w_0,w_a)$ and the same $\Omega_m$, denote by
$\mathbf O_{\rm CPL}(w_0,w_a)=s_{\rm CPL}\mathbf t_{\rm CPL}(w_0,w_a)$ its
prediction, with $s_{\rm CPL}$ fitted to the DESI DR2 data, and by
$\boldsymbol\mu_{\rm CPL}(w_0,w_a)$ its distance moduli. We define
\begin{equation}
\chi^2_{\rm dist,BAO}=\min_s
(s\,\mathbf t_{\rm exact}-\mathbf O_{\rm CPL})^{T}C_{\rm BAO}^{-1}
(s\,\mathbf t_{\rm exact}-\mathbf O_{\rm CPL}),
\label{eq:chi2dist_bao}
\end{equation}
where $C_{\rm BAO}$ is the DESI DR2 covariance matrix. Since $s$ is free, Eq.~(\ref{eq:chi2dist_bao}) optimizes the relative
normalization of the two predictions; the data enter only through
$s_{\rm CPL}$, which fixes the absolute amplitude, in units of the measured
$D/r_d$, at which $C_{\rm BAO}$ is applied. For the 1590 Pantheon+
supernovae with $z_{\rm HD}>0.01$, we use the distance modulus
$\mu=5\log_{10}[(1+z_{\rm hel})D_M(z_{\rm HD})]$, with $D_M$ in units of
$c/H_0$, and define
\begin{equation}
\chi^2_{\rm dist,SN}=\min_{\Delta M}
(\Delta\boldsymbol\mu-\Delta M\,\mathbf 1)^{T}C_{\rm SN}^{-1}
(\Delta\boldsymbol\mu-\Delta M\,\mathbf 1),
\label{eq:chi2dist_sn}
\end{equation}
where $\Delta\boldsymbol\mu\equiv\boldsymbol\mu_{\rm exact}-\boldsymbol\mu_{\rm
CPL}$, $\mathbf 1$ is a vector of ones, $\Delta M$ is a constant magnitude
offset, and $C_{\rm SN}$ is the Pantheon+ statistical and systematic
covariance matrix. The free parameters $s$ and $\Delta M$ absorb the
unknown $r_d$, absolute magnitude, and $H_0$, so no values are assumed for
them; both minimizations are analytic. Because $s$ and $\Delta M$ are
profiled, $\chi^2_{\rm dist}$ measures the difference in the shapes of the
predicted distance--redshift relations after allowing a free overall
normalization, rather than the discrepancy at a common fixed $H_0r_d$; this
is the relevant separation when these normalizations are free parameters of
the BAO and SN likelihoods. Both quantities are functions of $(w_0,w_a)$; unless stated otherwise they are
evaluated at the mapped parameters $(w_0^{\rm eff},w_a^{\rm eff})$ of
Eq.~(\ref{eq:cpl-fit}).
Within the 95\% regions these are at most $0.001$, $0.04$, and $0.54$ (BAO) and $0.001$, $0.004$, and $0.013$ (SN)
for the exponential, PNGB, and IPL models. These values indicate that the
differences between the exact and mapped predictions are small in the metric
defined by the observational covariances and are unlikely to be resolved by
the current BAO and supernova measurements.
%, i.e.\ below a $1\sigma$ separation in all cases, so the exact and mapped predictions are indistinguishable with current BAO and supernova data.

Finally, we repeated the inference with four alternative mappings: (i) the fit
of Eq.~(\ref{eq:cpl-fit}) restricted to $z\le0.7$; (ii) nodes uniform in $z$;
(iii) $(w_0^{\rm eff},w_a^{\rm eff})$ replaced by the values of $(w_0,w_a)$
that minimize $\chi^2_{\rm dist,BAO}(w_0,w_a)+\chi^2_{\rm dist,SN}(w_0,w_a)$,
i.e.\ the CPL model whose BAO and SN predictions are closest to those of the
exact solution; and (iv) a likelihood-ratio
reweighting of the baseline weights by $e^{-\Delta\chi^2_{\rm data}/2}$, where
$\Delta\chi^2_{\rm data}=\chi^2_{\rm BAO+SN}({\rm exact})-\chi^2_{\rm BAO+SN}({\rm CPL})$
is computed against the data with full covariances, with $c/(H_0r_d)$ and the
SN magnitude offset minimized separately for each prediction. Tests (iii) and
(iv) omit the AP
term, for which the AP-window residuals above serve as the check; test (iv)
replaces only the BAO and SN contributions while the AP information is still
carried by $\widehat P_b$, so it is a diagnostic of mapping sensitivity, not a
complete model-specific likelihood evaluation. The largest
shift of any parameter mean is $0.02$, $0.05$, and $0.04$ of its 68\%
half-width for the three models (Table~\ref{tab:validation}), and the 16th
and 84th percentiles shift by at most $0.05$ of the half-widths. These
sensitivity tests show that the dependence of the quoted constraints on the
mapping prescription is small compared with the statistical width of the
induced distributions; they are diagnostics rather than a formal
systematic-error budget.

%%%%%%%%%%%%%%%%%%%%%%%%%%%%%%%%%%%%%%%%%%%%
A notable and physically important result common to all three models is
%the strong confinement of viable realizations to a narrow locus in the effective $(w_0^{\rm eff}, w_a^{\rm eff})$ plane, substantially tighter than the raw CPL posterior.
the strong confinement of viable realizations to a narrow locus in the
effective $(w_0^{\rm eff}, w_a^{\rm eff})$ plane, substantially tighter
than the external CPL distribution. We reiterate that this CPL plane is used throughout only as a compressed, approximate coordinate system for comparing scalar-field histories, and not as a physical model in its own right (Section~\ref{sec2-4}).
This behavior is not a numerical artifact of the mapping procedure, but
reflects the restricted phase space imposed by canonical scalar-field
dynamics: physical consistency conditions---positive-definite kinetic
energy, smooth potential evolution, and the requirement of late-time
acceleration---severely limit the range of admissible dark energy
%histories, concentrating viable models along well-defined directions in CPL space. This is fully consistent with independent theoretical analyses of generic quintessence trajectories \citep{Marsh:2014xoa,Shlivko:2024llw}.
histories, concentrating viable models along well-defined directions in
CPL space. The dynamics thus determine the direction and
width of the locus, whereas the position and extent of the induced 68\% and
95\% regions along it also depend on the observational weighting and the
adopted priors.
This is fully consistent with independent theoretical analyses of generic
quintessence trajectories \citep{Marsh:2014xoa,Shlivko:2024llw}. 
%%%%%%%%%%%%%%%%%%%%%%%%%%%%%%%%%%%
The likelihood-guided mapping method efficiently identifies the regions of
each quintessence model's parameter space that are consistent with
current late-time data, without requiring a full model-specific likelihood recomputation. By providing a systematic and computationally efficient bridge between
model-independent geometric constraints and the fundamental parameter
spaces of scalar-field dark energy models, the likelihood-guided mapping
approach developed here offers a versatile tool for the comparative
assessment of quintessence models in the era of precision late-time cosmology.
Future extensions incorporating additional probes, higher-redshift AP
measurements, and upcoming DESI data releases will enable sharper
discrimination among competing quintessence scenarios.\\
 
 %--------------------------------------------------------
\begin{acknowledgments}
We thank the anonymous referee for constructive comments on this work. 
ZD is supported by the Korea Institute for Advanced Study (KIAS) under grant No. 6G097301. CBP is supported by the KIAS Individual Grant QP016901 at the Korea Institute for Advanced Study (KIAS) and by the National Research Foundation of Korea (NRF) grant funded by the Korean government (MSIT; RS-2024-00360385). KWN is supported in part by the National Science and Technology  Council of Taiwan, Republic of China, under Grant No. NSTC 114-2112-M-001-015.
\end{acknowledgments}
\section*{Data Availability}
The CPL probability distribution $P_b(\Omega_m,w_0,w_a)$ used in this work
was derived in Ref.~\cite{Dong:2025ukl}. The publicly available DESI DR2
BAO~\cite{DESI:2025zgx} and Pantheon+~\cite{Scolnic:2021amr,Brout:2022vxf}
data were used only in the validation tests of Sec.~\ref{sub:dis}. The data
and scripts generated in this study are available from the authors upon
reasonable request.

\bibliography{apssamp}% Produces the bibliography via BibTeX.

\end{document}